%% file: arxiv.tex
\documentclass[11pt]{article}
\usepackage[margin=1in]{geometry}
\usepackage[T1]{fontenc}
\usepackage{lmodern}
\usepackage{amsmath,amsfonts,amssymb}
\usepackage{amsthm}
\usepackage{array}
\usepackage{graphicx}
\usepackage{tikz}
\usepackage{mathtools}
\usepackage{url}
\usepackage[numbers,sort&compress]{natbib}
\usepackage[colorlinks=true,linkcolor=blue!50!black,citecolor=blue!50!black,urlcolor=blue!50!black]{hyperref}
\usepackage[capitalise,nameinlink]{cleveref}
\input{macros}
\newlength{\figw}\AtBeginDocument{\setlength{\figw}{0.48\textwidth}}  
\newcommand{\thfig}[2]{\includegraphics[scale=0.63]{#2}}  

\newcommand{\IEEEPARstart}[2]{#1#2}
\newenvironment{IEEEproof}{\begin{proof}}{\end{proof}}
\newcommand{\IEEEQED}{\ensuremath{\square}}
\newenvironment{IEEEkeywords}{\par\noindent\textbf{Keywords:}}{\par}
\numberwithin{equation}{section}

\title{Opinion Dynamics Across Coupled Topics: A Multidimensional Friedkin--Johnsen Model of Polarization, Disagreement, and Algorithmic Filtering}
\author{Isabela Tellechea Coluccio\thanks{Department of Computer Science, Universidad de Chile, and CENIA, Chile.}
\and Mircea Petrache\thanks{Department of Mathematics, Pontificia Universidad Cat\'olica de Chile, and CENIA, Chile.}
\and Andr\'es Abeliuk\footnotemark[1]}
\date{}

\begin{document}
\maketitle

\begin{abstract}
\input{sections/abstract}
\end{abstract}


\input{sections/intro}
\input{sections/related-work}
\input{sections/model}
\input{sections/theory}
\input{sections/experiments}
\input{sections/discussion}

\bibliographystyle{IEEEtranN}
\bibliography{references}

\clearpage
\appendix
\renewcommand{\thefigure}{\thesection.\arabic{figure}}
\counterwithin{figure}{section}
\counterwithin{table}{section}
\input{sections/app-proofs}
\input{sections/app-experiments}

\end{document}

%% file: macros.tex
\DeclareMathOperator*{\argmin}{arg\,min}

\DeclareMathOperator{\diag}{diag}
\newcommand{\one}{\mathbf{1}}
\newcommand{\Pz}[1][z]{\mathcal{P}_{#1}}
\newcommand{\Dz}[1][z]{\mathcal{D}_{#1}}
\newcommand{\Iz}[1][z]{\mathcal{I}_{#1}}
\newcommand{\Mz}[1][z]{\mathcal{M}_{#1}}

\newcommand{\R}{\mathbb{R}}
\newcommand{\Lw}{L_{W}}
\newcommand{\Dw}{D_{W}}

\theoremstyle{plain}
\newtheorem{theorem}{Theorem}
\newtheorem{proposition}{Proposition}
\newtheorem{corollary}{Corollary}
\newtheorem{lemma}{Lemma}
\theoremstyle{definition}

\newtheorem{assumption}{Assumption}
\newtheorem{remark}{Remark}

%% file: sections/abstract.tex
Models of polarization and filter bubbles usually describe each person with a single opinion, yet people hold views on many related topics that influence each other. We introduce a multidimensional Friedkin--Johnsen (FJ) model in which a neighbor's opinion on one topic can influence a user's opinion on another. We call this cross-topic influence \emph{coupling}, and show that the main one-dimensional results still hold. The equilibrium is unique, is reached geometrically, and minimizes disagreement plus internal conflict. Two mechanisms are new. First, mean opinion moves between topics, which adds a mean-energy term to the conservation law of polarization, disagreement, and internal conflict. Second, when coupling is uniform, meaning that it is the same fraction of same-topic influence for every pair of neighbors, polarization splits into two parts. One is common to all topics and cannot grow as coupling gets stronger. The other captures the contrasts between topics, which coupling shrinks. Experiments on 2{,}545 synthetic networks and a two-topic Reddit network show the consequences. Conflict concentrates on the topics where communities disagree, and coupling spreads it across topics while reducing overall polarization to about a quarter. Coupling also limits filter bubbles. A recommender that minimizes disagreement, adapted from Chitra and Musco, sharply increases polarization only when topics are independent, and on Reddit coupling turns this amplification into a reduction. Overall, polarization depends not only on who is connected to whom, but also on how the issues themselves are connected.

%% file: sections/intro.tex
\section{Introduction}\label{sec:intro}

\IEEEPARstart{S}{ince} their emergence, online social media platforms have profoundly altered how people communicate and form opinions~\cite{ausat-2023,weeks-2017}. Although they can expose users to a wide range of content, their recommendation and filtering algorithms decide which connections and information each person has access to~\cite{bozdag-2013,zhang-2021}. This raises the concern that platforms promote \emph{filter bubbles}~\cite{pariser}, spaces curated for users to engage mostly with like-minded peers, that reduce exposure to differing opinions and may amplify societal polarization~\cite{levin-2021}. Opinion dynamics models are a standard tool for studying these effects, since they are useful for separating the outcomes of the social process itself from the ones caused by an algorithm that modifies it~\cite{fj-3,fj-2,filter-bubbles}.

One of the most influential frameworks is the Friedkin--Johnsen (FJ) model~\cite{fj-model}, in which users repeatedly average their own fixed \emph{innate} opinion with the current opinions of their neighbors. Its equilibrium has a closed form, and metrics such as polarization (the deviation of opinions from their average) and disagreement (the misalignment of opinions among neighbors) are quadratic forms of it~\cite{bindel-2015,fj-3}. Using this structure, Chitra and Musco~\cite{filter-bubbles} defined a \emph{network administrator}, a recommendation algorithm that reweights edges to minimize disagreement as a proxy for engagement. They showed that even a small amount of filtering can increase polarization by orders of magnitude, while a simple regularization term largely prevents this effect.

All of these results describe a person's stance with a single number, representing just one topic of discussion. However, political science and sociology have long emphasized that people's opinions form belief systems, where positions on different issues are interdependent and their alignment is itself a central dimension of polarization~\cite{converse-1964,baldassarri-2008,dellaposta-2020}. Existing multidimensional models~\cite{parsegov-2015,friedkin-2016,zhou-2022,baumann-2021} mostly study convergence, consensus, or ideological alignment, rather than the polarization-disagreement trade-off that recommendation algorithms manipulate. This leaves an open question: which one-dimensional conclusions about polarization and algorithmic filtering still hold when users have opinions on many interacting topics, and what new phenomena appear?

This paper answers that question by proposing a direct multidimensional extension of the FJ model, where each user holds a vector of opinions on $m$ topics and a neighbor's opinion on one topic can influence the user's opinion on another. These interactions generate a more complex dynamic, which we capture with a block-structured Laplacian matrix over all pairs of topics. Our contributions are the following:

\begin{enumerate}
\item \textbf{Model and metrics} (Section~\ref{sec:model}). We define the multidimensional FJ model, its Laplacian matrix, and its per-topic and global polarization, disagreement, and internal conflict, all of which reduce exactly to standard metrics when $m$, the amount of topics, is equal to 1.

\item \textbf{Theory} (Section~\ref{sec:theory}). The model extends several one-dimensional results to $m$ topics. Theorem~\ref{thm:conv} proves that it always converges to a unique equilibrium, and Theorem~\ref{thm:var} establishes that this equilibrium minimizes disagreement plus internal conflict, although the conservation law from~\cite{filter-bubbles} acquires a new mean-energy term. Theorem~\ref{thm:means} shows that only the global mean opinion is conserved, giving an exact formula for the transfer of means across topics. Theorem~\ref{thm:uniform} states that when every pair of topics is coupled with the same strength $\alpha$, the equilibrium separates into two parts: each user's average opinion across topics (the \emph{common mode}), which follows an FJ model with stronger social influence, and the differences between their opinions on different topics (the \emph{contrast modes}), which shrink. As a result, the polarization of the common mode does not increase with the coupling strength or the number of topics. We also bound the effect of weak coupling on the equilibrium (Proposition~\ref{prop:weak}).

\item \textbf{Experiments} (Sections~\ref{sec:setup}--\ref{sec:results}). Using $2{,}545$ stochastic block model (SBM) networks and a two-topic Reddit network~\cite{dataset}, we find four insights. (i) Cross-topic coupling reduces equilibrium polarization to about a quarter and spreads conflict across topics. (ii) Per-topic disagreement is fragile. Even weak cross-topic interactions change the metric considerably while leaving polarization intact, and with coupling it becomes negative for some topic in up to $62\%$ of networks. (iii) A multidimensional adaptation of the recommendation algorithm from~\cite{filter-bubbles} only produces filter-bubble jumps in polarization (up to $+156\%$) when topics are independent, and for every nonzero coupling strength tested, no network's polarization increases by more than about $2.5\%$. (iv) In the Reddit network, stronger coupling turns the algorithm's amplification of polarization into a reduction, matching the theory.
\end{enumerate}

These results suggest that, under certain conditions, platforms could pursue engagement while limiting the filter bubble effect. Proofs and additional experiments are included in the Appendix, and the code is publicly available at \url{https://github.com/isabelatc/md-opinions}.

%% file: sections/related-work.tex
\section{Related Work}\label{sec:rw}

\subsection{Opinion Dynamics on a Single Topic}

Opinion dynamics models describe the \emph{social process} as the way participants in a network update their opinions considering others' stances. In the DeGroot model~\cite{degroot-model}, individuals repeatedly average their neighbors' current opinions, reaching a consensus under mild connectivity conditions. The Friedkin--Johnsen (FJ) model~\cite{fj-model} adds constant \emph{innate} opinions, so disagreement can persist at equilibrium; see~\cite{proskurnikov-2017} for a survey. For undirected graphs, the FJ equilibrium $z^*=(L+I)^{-1}s$ minimizes the sum of disagreement and internal conflict~\cite{bindel-2015}, which has enabled a body of work on measuring and controlling polarization, disagreement, and opinions through interventions on the network or the users~\cite{fj-3,fj-2,fj-1,fj-4,fj-5,li-eval}.

\subsection{Multidimensional Opinion Dynamics}

Opinion dynamics have also been studied in higher dimensions, addressing aspects such as termination times~\cite{etesami-2013}, robustness of equilibrium~\cite{stamoulas-2018}, convergence~\cite{lorenz-2003}, and the conservation of the mean opinion~\cite{pedraza-2021}. Closest to our work, Parsegov et al.~\cite{parsegov-2015} and Friedkin et al.~\cite{friedkin-2016} extend the FJ model to interdependent topics through an \emph{intrapersonal} logic matrix that couples a user's own opinions across issues, while Zhou and Wu~\cite{zhou-2022} add a stubbornness level that grows over time. These works focus mainly on stability and convergence conditions. Physics-inspired models show how ideological alignment between topics can emerge from interactions between similar stances~\cite{baumann-2021}, and sociological work studies how this alignment relates to mass polarization~\cite{baldassarri-2008,dellaposta-2020}.

\subsection{Filter Bubbles and Recommendation Algorithms}

Pariser~\cite{pariser} introduced the term \emph{filter bubble} to describe personalized spaces that platforms create for each user. Studies examine their effect on content diversity~\cite{nguyen-2014,areeb-2023} and associate them with misinformation~\cite{difranzo-2017}. Chitra and Musco~\cite{filter-bubbles} connected these ideas with the single-topic FJ model through a \emph{network administrator}, a recommendation algorithm that repeatedly reweights edges to minimize disagreement. They derived the conservation law $\mathcal{P}+2\mathcal{D}+\mathcal{I}=\|s\|^2$ (for mean-centered $s$), and showed on Twitter and Reddit networks that the non-regularized algorithm can increase polarization by several orders of magnitude, while a regularization term largely mitigates this effect.

\subsection{Positioning of This Work}

Our model differs from~\cite{parsegov-2015,friedkin-2016} in where the coupling between topics occurs. In our case, it is \emph{interpersonal}: user $j$'s opinion on topic $b$ influences user $i$'s opinion on topic $a$, while a person's self-influence across topics is excluded. Therefore, the coupling enters a single symmetric Laplacian matrix, and the framework from~\cite{fj-3,filter-bubbles} carries over directly. To our knowledge, no previous study addresses polarization, disagreement, internal conflict, and a disagreement-minimizing recommendation algorithm simultaneously in a multidimensional FJ setting.

%% file: sections/model.tex
\section{Multidimensional Opinion Dynamics Model}\label{sec:model}

\paragraph*{Notation}
Vectors are columns. $I_x$ is the $x\times x$ identity matrix and $\one_x$ is the all-ones $x$-dimensional vector. Indices $i,j\in\{1,\dots,n\}$ denote users, while $a,b\in\{1,\dots,m\}$ denote topics. For a vector $z\in\R^{mn}$, $z^{[a]}\in\R^n$ refers to all users on topic $a$, and $z^{[a]}_i$ refers to user $i$ on topic $a$. For a matrix $X\in\R^{mn\times mn}$, $X^{[a,b]}\in\R^{n\times n}$ is the block that relates topic $b$ to topic $a$. The symbol $\otimes$ denotes the Kronecker product.

\subsection{Opinions, Influence, and Network Matrices}
We consider a social network with $n$ users and $m\ge 1$ topics, where each topic is a subject on which an individual can form an opinion. Since every topic has two extremes, an opinion on it is a real number in $[-1,1]$, and a value of $0$ is considered neutral. All topics are assumed to be defined consistently, so that numerically close opinions represent agreement. Each user $i$ also holds a constant \emph{innate} opinion $s^{[a]}_i$ on every topic $a$, which represents their inherent thoughts on it, and we collect all of them in the vector $s\in[-1,1]^{mn}$, ordered by topic, vertically stacking each $s^{[a]}$.

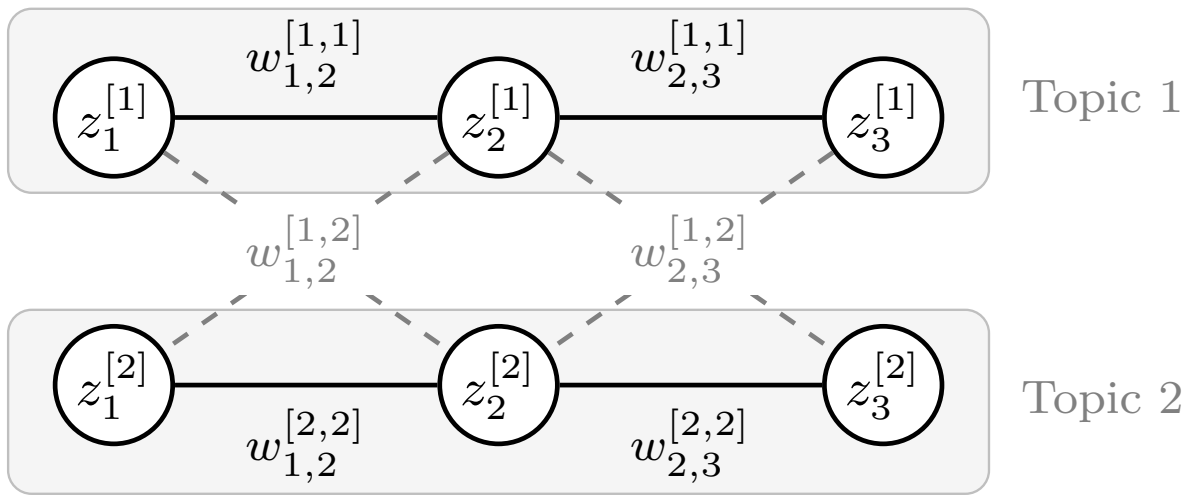
\begin{figure}[!t]
\centering
\resizebox{\figw}{!}{%
\begin{tikzpicture}[x=1.15cm,y=1cm,
  nd/.style={circle,draw,thick,minimum size=20pt,inner sep=0pt,font=\footnotesize},
  same/.style={thick},
  cross/.style={thick,dashed,gray}]
\foreach \t/\y/\lab/\lo/\hi in {1/1.6/{Topic 1}/0.45/0.65,2/0/{Topic 2}/0.65/0.45}{
  \draw[rounded corners,fill=gray!8,draw=gray!50] (-0.55,\y-\lo) rectangle (4.55,\y+\hi);
  \node[anchor=west,font=\scriptsize,gray] at (4.6,{\y+(\hi-\lo)/2}) {\lab};
  \foreach \i/\x in {1/0,2/2,3/4}{\node[nd,fill=white] (n\i\t) at (\x,\y) {$z^{[\t]}_{\i}$};}
}
\draw[same] (n11) -- node[above,font=\scriptsize]{$w^{[1,1]}_{1,2}$} (n21);
\draw[same] (n21) -- node[above,font=\scriptsize]{$w^{[1,1]}_{2,3}$} (n31);
\draw[same] (n12) -- node[below,font=\scriptsize]{$w^{[2,2]}_{1,2}$} (n22);
\draw[same] (n22) -- node[below,font=\scriptsize]{$w^{[2,2]}_{2,3}$} (n32);
\draw[cross] (n11) -- (n22); \draw[cross] (n21) -- (n12);
\draw[cross] (n21) -- (n32); \draw[cross] (n31) -- (n22);
\node[font=\scriptsize,gray,fill=white,inner sep=1pt] at (1,0.8) {$w^{[1,2]}_{1,2}$};
\node[font=\scriptsize,gray,fill=white,inner sep=1pt] at (3,0.8) {$w^{[1,2]}_{2,3}$};
\end{tikzpicture}}
\caption{Model structure for $n=3$ users and $m=2$ topics. Solid edges represent same-topic influence, and dashed edges represent cross-topic influence, between different users. There is no connection between a user's own opinions (Assumption~\ref{asp:self}).}
\label{fig:model}
\end{figure}

The influence between users' opinions is described by a \emph{modified adjacency matrix} $A\in\R^{mn\times mn}$, with blocks $A^{[a,b]}$. Each entry $w^{[a,b]}_{i,j}=A^{[a,b]}_{i,j}\in[0,1)$ represents the weight in which user $j$'s opinion on topic $b$ influences user $i$'s opinion on topic $a$. The diagonal blocks ($a=b$) contain the \emph{same-topic} influences, while the off-diagonal ones contain the \emph{cross-topic} influences (Fig.~\ref{fig:model}).

\begin{assumption}[Reciprocity]\label{asp:sym}
$w^{[a,b]}_{i,j}=w^{[a,b]}_{j,i}=w^{[b,a]}_{i,j}$ for all $i,j,a,b$. Therefore, $A$ and all of its blocks $A^{[a,b]}$ are symmetric, and $A^{[a,b]}=A^{[b,a]}$.
\end{assumption}

\begin{assumption}[No direct self-influence]\label{asp:self}
$w^{[a,b]}_{i,i}=0$ for all $i,a,b$. This means that a user's opinion on one topic does not directly affect their own opinion on another one, so every cross-topic influence comes from their neighbors. Also, every user is connected to at least one other user.
\end{assumption}

Reciprocity reflects interactions based on mutual communication, such as friendships, and keeps the model comparable to the one-dimensional FJ setting. Then, the \emph{modified degree} of user $i$ on topic $a$ adds the weights of all their connections associated to that topic, across every dimension:
\begin{equation}\label{eq:deg}
d^{[a]}_i=\sum_{b=1}^m\sum_{j=1}^n w^{[a,b]}_{i,j},
\end{equation}
with $D=\diag\big(d^{[1]}_1,\dots,d^{[1]}_n,\dots,d^{[m]}_n\big)$. Using the same method as in any other graph, the \emph{topic-aware Laplacian} is defined as $L=D-A$, so its blocks satisfy $L^{[a,a]}=D^{[a]}-A^{[a,a]}$ and $L^{[a,b]}=-A^{[a,b]}$ for $a\neq b$. When $m=1$, $L$ is the standard weighted graph Laplacian. Its quadratic form, proved in Appendix~\ref{app:proofs}, is the following:
\begin{equation}\label{eq:quad}
z^\top L z=\frac12\sum_{i,j=1}^n\sum_{a,b=1}^m w^{[a,b]}_{i,j}\big(z^{[a]}_i-z^{[b]}_j\big)^2 .
\end{equation}

\subsection{Social Process}
The social process starts with $z^{(0)}=s$. In every step, all users update their opinions simultaneously, as a weighted average of their own innate opinion (with weight $1$) and the current opinions of their neighbors on all topics:
\begin{equation}\label{eq:update}
z^{[a](t)}_i=\frac{s^{[a]}_i+\sum_{b,j} w^{[a,b]}_{i,j}\,z^{[b](t-1)}_j}{1+d^{[a]}_i}.
\end{equation}
For the whole network, it can be written as:
\begin{equation}\label{eq:update_full}
z^{(t)}=(D+I)^{-1}\big(s+Az^{(t-1)}\big).
\end{equation}
Hence, the opinions on a topic do not only depend on the neighbors' stances on that same issue, but on the other topics as well. Since \eqref{eq:update} is a convex combination of values in $[\min s,\max s]$, every updated opinion remains in that interval. The equilibrium set of opinions is defined as $z^*=\lim_{t\to\infty}z^{(t)}$, and Section~\ref{sec:theory} shows that it always exists and is equal to:
\begin{equation}\label{eq:zeq}
z^*=(L+I)^{-1}s .
\end{equation}

\subsection{Metrics}
Let $\mu^{[a]}_z=\frac1n\one_n^\top z^{[a]} \in [-1, 1]$ be the mean opinion on topic $a$, and $\bar z^{[a]}=z^{[a]}-\mu^{[a]}_z\one_n \in \mathbb{R}^n$ the mean centered opinions on that topic. We define polarization, disagreement, and internal conflict for each topic, and their global versions as the average across topics:
\begin{align}
\Pz^{[a]}&=\|\bar z^{[a]}\|^2, &\Pz&=\tfrac1m\textstyle\sum_a\Pz^{[a]}=\tfrac1m\|\bar z\|^2,\label{eq:P}\\
\Dz^{[a]}&=\textstyle\sum_{b}z^{[a]\top}L^{[a,b]}z^{[b]}, &\Dz&=\tfrac1m\textstyle\sum_a\Dz^{[a]}=\tfrac1m z^\top Lz,\label{eq:D}\\
\Iz^{[a]}&=\|z^{[a]}-s^{[a]}\|^2, &\Iz&=\tfrac1m\textstyle\sum_a\Iz^{[a]}=\tfrac1m\|z-s\|^2 .\label{eq:I}
\end{align}
Polarization measures how far opinions are from each topic's mean, disagreement captures the misalignment between neighbors (considering cross-topic influences), and internal conflict reflects how far the expressed opinions are from the innate ones. When $m=1$, these definitions are equal to the metrics in~\cite{fj-3,filter-bubbles}. We also use the \emph{mean energy}:
\begin{equation}\label{eq:M}
\Mz=\frac nm\sum_{a=1}^m\big(\mu^{[a]}_z\big)^2,
\end{equation}
which is the same for $z^*$ and $s$ when $m=1$, but, as we show later, not when $m > 1$.

\begin{remark}[Same-topic and cross-topic disagreement]\label{rem:dsplit}
The disagreement on topic $a$ can be separated into two contributions: $\Dz^{[a]}=z^{[a]\top}L^{[a,a]}z^{[a]}+\sum_{b\neq a}z^{[a]\top}L^{[a,b]}z^{[b]}$, a same-topic and a cross-topic one. The cross-topic term behaves like a correction to the same-topic value, and it can be negative, so $\Dz^{[a]}$ may take negative values as well. Despite this, $\Dz\ge 0$ always holds, considering ~\eqref{eq:quad}. Then, the disagreement per topic is an accounting quantity rather than a distance, which is relevant for the experiments (Section~\ref{sec:res-ic}).
\end{remark}

%% file: sections/theory.tex
\section{Theoretical Results}\label{sec:theory}

In this section, we extend the main results for the one-dimensional FJ model~\cite{bindel-2015,fj-3,filter-bubbles} to $m$ coupled topics, highlighting the aspects that are new in the multidimensional setting. All proofs are presented in Appendix~\ref{app:proofs}.

\subsection{Convergence of Opinions}

\begin{theorem}[Existence, uniqueness, and convergence]\label{thm:conv}
Under Assumptions~\ref{asp:sym}--\ref{asp:self}, the following statements hold:
\begin{enumerate}
\item[(i)] $L$ is symmetric positive semidefinite with $L\one_{mn}=0$, and $L+I$ is positive definite. Hence, $z^*=(L+I)^{-1}s$ is the unique fixed point of~\eqref{eq:update_full}.
\item[(ii)] Let $M=(D+I)^{-1}A$, $\rho_{\max}=\max_{i,a}d^{[a]}_i/(1+d^{[a]}_i)<1$, and $\|x\|_{D+I}=\sqrt{x^\top(D+I)x}$. For every initial vector $z^{(0)}$, the errors $e^{(t)}=z^{(t)}-z^*$ satisfy
$\|e^{(t)}\|_\infty\le\rho_{\max}\|e^{(t-1)}\|_\infty$ and
$\|e^{(t)}\|_{D+I}\le\rho(M)\;\!\|e^{(t-1)}\|_{D+I}$, with spectral radius $\rho(M)\le\rho_{\max}<1$. The same contractions hold for successive updates $z^{(t+1)}-z^{(t)}$, so convergence is geometric and monotone in both norms.
\item[(iii)] Monotonicity in the Euclidean norm does \emph{not} hold in general: there exist networks and innate opinions $s\in[-1,1]^{mn}$ with $\|e^{(1)}\|_2>\|e^{(0)}\|_2$.
\end{enumerate}
\end{theorem}

In other words, opinions always reach a unique equilibrium, and they move closer to it with every step when distances are weighted by the degrees of the users. Part~(iii) shows that this is not necessarily the case for the Euclidean distance, since $M$ is not symmetric when degrees are heterogeneous (Appendix~\ref{app:counterexample} presents a star graph where this happens). Also, the equilibrium depends only on $L$ and $s$, so the process ends at the same point even if it does not start from the innate opinions.

\subsection{Equilibrium as a Minimizer and Conservation Law}

\begin{theorem}[Minimization and conservation]\label{thm:var}
Let $\breve{\mathcal{P}}_z=\frac1m\|z\|^2$ denote the non-centered polarization. For every network:
\begin{enumerate}
\item[(i)] $z^*=\argmin_{z\in\R^{mn}}\ \Dz+\Iz$, and the minimizer is unique.
\item[(ii)] $\breve{\mathcal P}_{z^*}+2\Dz[z^*]+\Iz[z^*]=\frac1m\|s\|^2$.
\item[(iii)] $\Pz[z^*]+2\Dz[z^*]+\Iz[z^*]+\Mz[z^*]=\frac1m\|s\|^2$.
\end{enumerate}
\end{theorem}

Part~(iii) follows from~(ii) because the non-centered polarization splits into $\breve{\mathcal P}_z=\mathcal P_z+\mathcal M_z$. 

\begin{corollary}[Conservation law with mean energy]\label{cor:budget}
Let $\Pz[s]=\frac1m\|\bar s\|^2$ be the innate polarization. Then:
\begin{equation}\label{eq:budget}
\Pz[z^*]+2\Dz[z^*]+\Iz[z^*]=\Pz[s]+\big(\Mz[s]-\Mz[z^*]\big).
\end{equation}
In the one-dimensional case (or for decoupled topics), $\Mz[z^*]=\Mz[s]$, and~\eqref{eq:budget} reduces to $\Pz[z^*]+2\Dz[z^*]+\Iz[z^*]=\Pz[s]$~\cite{filter-bubbles}.
\end{corollary}

For $m=1$, the innate polarization is a fixed budget shared by polarization, disagreement, and internal conflict. Therefore, an administrator that reduces disagreement must relocate that amount into $\Pz$ or $\Iz$~\cite{filter-bubbles}, which is how filter bubbles can emerge. Corollary~\ref{cor:budget} shows that, with coupled topics, this total is no longer fixed, since it changes with the per-topic means through the new term $\Mz[s]-\Mz[z^*]$.

\subsection{Mean Opinions Across Topics}

\begin{theorem}[Mean conservation and cross-topic mean transfer]\label{thm:means}
Let $c^{[a,b]}_j=\sum_i w^{[a,b]}_{i,j}$ be the total cross-topic weight of user $j$ between topics $a$ and $b$. Then:
\begin{enumerate}
\item[(i)] The global mean is conserved: $\sum_a\mu^{[a]}_{z^*}=\sum_a\mu^{[a]}_s$.
\item[(ii)] Each per-topic mean follows the exact transfer law:
\begin{equation}\label{eq:transfer}
\mu^{[a]}_{z^*}=\mu^{[a]}_s-\frac1n\sum_{b\neq a}\sum_{j=1}^n c^{[a,b]}_j\big(z^{*[a]}_j-z^{*[b]}_j\big).
\end{equation}
\end{enumerate}
\end{theorem}

Equation~\eqref{eq:transfer} has a clear social interpretation: the average opinion on a topic moves toward the one on another topic, in proportion to the cross-topic weights of users who hold different positions on the two topics. In other words, the mean opinion is redistributed across topics, but it is not created or destroyed. This mechanism has no counterpart in the one-dimensional FJ model, where the mean of the expressed opinions always equals the mean of the innate ones, and the same holds for every topic when there are no cross-topic weights.

\subsection{Common and Contrast Modes Under Uniform Coupling}

The previous results hold for any network, but they do not say how the strength of cross-topic influence changes the equilibrium. To study this, we consider the simplest way of adding cross-topic weights: all topics share the same social connections, and the cross-topic influence is a fraction $\alpha\in[0,1]$ of the same-topic one. This is the construction used for the Reddit network in~\cite{tellechea-2026}, where $A^{[1,2]}=A^{[2,1]}=\alpha A^{[1,1]}=\alpha A^{[2,2]}$.

Formally, let $W\in\R^{n\times n}$ be a symmetric weight matrix with only zeros in its diagonal, which describes the influences between users. Its degrees are defined as $\Dw=\diag(W\one)$ and its Laplacian as $\Lw=\Dw-W$. For two topics, the modified adjacency matrix of the network is
\begin{equation}\label{eq:A2}
A=\begin{pmatrix}W&\alpha W\\ \alpha W&W\end{pmatrix},
\end{equation}
which means that, if users $i$ and $j$ share a connection of strength $W_{ij}$, then $j$'s opinion on the same topic has weight $W_{ij}$ in $i$'s update, and $j$'s opinion on the other topic has weight $\alpha W_{ij}$. When $\alpha=0$ the topics are independent, and when $\alpha=1$ a neighbor's opinion on any topic counts as much as their opinion on the same one. For $m$ topics, the same structure is written compactly as $A=C_\alpha\otimes W$, where $C_\alpha$ is the $m\times m$ matrix with $1$ on the diagonal and $\alpha$ elsewhere. In this setting, every degree grows by the factor $\kappa=1+(m-1)\alpha$, that is, $D=I_m\otimes\kappa\Dw$, so coupling also adds influence.

\paragraph*{Intuition for two topics}

Instead of analyzing each topic separately, it is convenient to describe each user by two other quantities. The \emph{common mode} $\hat z=\frac12(z^{[1]}+z^{[2]})$ is the user's average opinion across topics, and the \emph{contrast mode} $\tilde z^{[1]}=z^{[1]}-\hat z=\frac12(z^{[1]}-z^{[2]})$ is how far their opinion on a topic is from that average. Writing the equilibrium equation $(L+I)z^*=s$ for each topic, then adding and subtracting both equations, yields two independent systems:
\begin{align}
(I+\kappa\;\!\Lw)\;\!\hat z^*&=\hat s,\label{eq:common2}\\
\big(I+(1-\alpha)\Lw+2\;\!\alpha\;\!\Dw\big)\;\!\tilde z^{*[1]}&=\tilde s^{[1]} .\label{eq:contrast2}
\end{align}
The first one corresponds exactly to the equilibrium of a one-dimensional FJ model on the network $W$, with innate opinions $\hat{s}$, and where every connection is multiplied by $\kappa=1+\alpha$. The second one has an extra term $2\;\!\alpha\;\!\Dw$, which pulls each user's two opinions toward each other, in proportion to how connected the user is. The same separation holds for any number of topics.

\begin{theorem}[Uniform coupling]\label{thm:uniform}
Let $A=C_\alpha\otimes W$ with $\alpha\in[0,1]$ and $\kappa=1+(m-1)\alpha$. For an opinion vector $z\in\R^{mn}$, let $\hat z=\frac1m\sum_a z^{[a]}\in\R^n$ be its \emph{common mode} and $\tilde z^{[a]}=z^{[a]}-\hat z\in\R^n$ its \emph{contrast modes}. Let $\Pi=I_n-\frac1n\one\one^\top$ be the matrix that subtracts the mean over users, so that $\Pz^{[a]}=\|\Pi\;\!z^{[a]}\|^2$, and define the \emph{common-mode} and \emph{contrast-mode polarizations} as $\hat{\mathcal P}_z=\|\Pi\;\!\hat z\|^2$ and $\tilde{\mathcal P}^{[a]}_z=\|\Pi\;\!\tilde z^{[a]}\|^2$, respectively. Also, let $d_{\min}=\min_i(\Dw)_{i,i}$ and $\beta=1+m\;\!\alpha\;\!d_{\min}\ge1$. Then:
\begin{enumerate}
\item[(a)] \emph{Polarization splits into the two modes:} for every $z\in\R^{mn}$,
\begin{equation}\label{eq:Psplit}
\Pz=\hat{\mathcal P}_z+\frac1m\sum_{a=1}^m\tilde{\mathcal P}^{[a]}_z.
\end{equation}
\item[(b)] \emph{The common mode follows a stronger FJ model:} $\hat z^*=(I+\kappa\;\!\Lw)^{-1}\hat s$, so, for a fixed $\hat s$, $\hat{\mathcal P}_{z^*}$ does not increase with $\alpha$ or with $m$.
\item[(c)] \emph{The contrast modes are damped:} for every topic $a$,
\begin{equation}\label{eq:contrast}
\big(I+(1-\alpha)\Lw+m\;\!\alpha\;\!\Dw\big)\;\!\tilde z^{*[a]}=\tilde s^{[a]},
\end{equation}
and therefore, for all topics $a$ and $b$,
\begin{gather*}
\|\tilde z^{*[a]}\|_\infty\le\frac{\|\tilde s^{[a]}\|_\infty}{\beta},\qquad
\tilde{\mathcal P}^{[a]}_{z^*}\le\frac{\|\tilde s^{[a]}\|^2}{\beta^2},\\
\big|\mu^{[a]}_{z^*}-\mu^{[b]}_{z^*}\big|\le\frac{\|\tilde s^{[a]}\|_\infty+\|\tilde s^{[b]}\|_\infty}{\beta}.
\end{gather*}
\end{enumerate}
In particular, by (a),
\begin{equation*}
\Pz[z^*]\le\hat{\mathcal P}_{z^*}+\frac{1}{m\;\!\beta^2}\sum_{a=1}^m\|\tilde s^{[a]}\|^2.
\end{equation*}
\end{theorem}

In other words, according to (a), polarization has a part shared by all topics and a part that differs between them, and coupling pushes each down in its own way. Part (b) extends~\eqref{eq:common2} to $m$ topics: since coupling multiplies every connection by $\kappa=1+(m-1)\alpha$, the polarization of the common mode cannot grow with $\alpha$ or $m$. From (c), the contrast modes shrink by a factor of at least $\beta$, so the opinions of each user on different topics get closer, and so do the per-topic means. When $\alpha=0$ we recover $m$ independent FJ models. The Reddit experiment (Section~\ref{sec:res-rec}) uses exactly this coupling with $m=2$, while the controlled-coupling experiments use a close variant where the cross-topic block is $\alpha$ times the average of the two same-topic blocks, so the theorem describes them approximately.

\subsection{Weak Coupling}

A natural question is how different the results are when cross-topic influence is ignored, as in the comparison between one and two dimensions from~\cite{tellechea-2026}. Let $z^{\circ}$ be the \emph{topic-isolated} equilibrium, obtained by solving each topic separately, $(L^{[a,a]}+I)z^{\circ[a]}=s^{[a]}$. Since $L^{[a,a]}$ keeps the full degrees $d^{[a]}_i$, this is the equilibrium in which the opinions of neighbors on other topics are ignored (counted as neutral), corresponding to the ``$m=1$'' case in~\cite{tellechea-2026}. Also, let
$\kappa_\times=\max_{i,a}\sum_{b\neq a}\sum_jw^{[a,b]}_{i,j}$ be the largest total cross-topic weight of any user on any topic.

\begin{proposition}[Stability under weak coupling]\label{prop:weak}
$\|z^*-z^{\circ}\|_\infty\le\kappa_\times\|z^{\circ}\|_\infty\le\kappa_\times$. Consequently, $\big|\sqrt{\mathcal P^{[a]}_{z^*}}-\sqrt{\mathcal P^{[a]}_{z^{\circ}}}\big|\le\sqrt n\;\!\kappa_\times$ for every topic $a$.
\end{proposition}

This means that no single opinion moves by more than $\kappa_\times$ when cross-topic weights are added, and, since polarization only depends on the opinions, it barely changes when those weights are small. On the other hand, per-topic disagreement can change considerably even if the opinions barely move, since its definition contains the cross-topic terms directly (Remark~\ref{rem:dsplit}), which are usually negative. When the same-topic part is small, the cross-topic terms can outweigh it and make $\Dz^{[a]}$ negative, a contrast with polarization that is clearly visible in the experiments (Section~\ref{sec:res-ic}).

%% file: sections/experiments.tex
\section{Experimental Setup}\label{sec:setup}

In this section, we describe the networks used to test the model and the three experiments performed on them: convergence (E1), initial conditions (E2), and a recommendation algorithm (E3). The last two are also repeated with a controlled amount of cross-topic coupling, which the original experiments of~\cite{tellechea-2026} did not vary.

\paragraph*{Synthetic networks}
Synthetic networks are generated with a stochastic block model (SBM), since its communities resemble the groups found in real social networks and its parameters make it possible to define controlled scenarios. Each network has $c$ communities of $100$--$200$ users, consistent with empirical estimates of the number of stable relationships a person can maintain~\cite{dunbar-1992,dunbar-2020}. Edge probabilities follow the LFR parameterization~\cite{lancichinetti-2008,lfr-2009},
\begin{equation}\label{eq:lfr}
p_{\mathrm{in}}=\frac{(1-\hat\mu)\,\hat k}{\bar n_c-1},\qquad p_{\mathrm{out}}=\frac{\hat\mu\,\hat k}{\bar n_c\,(c-1)},
\end{equation}
where $\bar n_c$ is the average community size, the mixing parameter $\hat\mu$ indicates how blurred the community boundaries are, and $\hat k$ is the average degree, about $30$ on average for a Facebook and a Twitter graph from SNAP~\cite{leskovec-2012}. Innate opinions are drawn from Gaussian distributions with community- and topic-specific means, clipped to $[-1,1]$. Same-topic weights are drawn independently for each topic from $U(0.002,1)$, and cross-topic weights from $U(0.001,\min w^{[a,a]})$ (Appendix~\ref{app:exp}). This last choice makes cross-topic connections two to three orders of magnitude weaker than same-topic ones ($\kappa_\times\approx0.05$--$0.16$ in E2), so the original random-network experiments fall into the \emph{weak-coupling} case of Proposition~\ref{prop:weak}. To study stronger coupling, we repeat E2 and E3 with \emph{controlled coupling}, setting every cross-topic block to $A^{[a,b]}=\alpha\,(A^{[a,a]}+A^{[b,b]})/2$ only on the existing edges, while the graph, the innate opinions, and the same-topic weights stay fixed. With $\alpha=0$ the topics are independent, and with $\alpha=1$ a neighbor's opinion on another topic counts as much as their opinion on the same one. All controlled runs use a fixed random seed (Appendix~\ref{app:exp}).

\paragraph*{Experiments}
\emph{E1 (convergence)} checks that the social process reaches the equilibrium of~\eqref{eq:zeq} by running~\eqref{eq:update_full} on 100 networks with $c\in[2,5]$, $m\in[2,10]$, and $n\le1{,}000$, until successive updates differ by less than $10^{-5}$.
\emph{E2 (initial conditions)} studies how the network structure and the innate opinions shape the equilibrium. It uses $1{,}200$ two-topic networks with two communities, 100 for each combination of four \emph{structural} cases and three \emph{opinion} cases (Table~\ref{tab:cases}). Opinion cases are defined by the gaps between the communities' innate means on each topic, $\delta c_a=|\mu^{[a]}_{s,1}-\mu^{[a]}_{s,2}|$, and between the topics within each community, $\delta t$. The low/high ranges are $\hat\mu\in[0.05,0.2]/[0.25,0.4]$, $\hat k\in[20,45]/[55,80]$, and approximately $\delta c_a,\delta t\in[0,0.4]/[0.6,1]$ (Appendix~\ref{app:exp}).
For each network, we also compare the equilibrium with the \emph{topic-isolated} one, $z^{\circ}$ (labeled ``$m=1$'' in the figures). The controlled-coupling version of E2 generates $1{,}200$ new networks in the same way and evaluates each one at $\alpha\in\{0,0.1,0.25,0.5,1\}$.
\emph{E3 (recommendation)} applies the recommendation algorithm described below to 15 SBM networks ($n\le400$, $m\in[2,5]$) with the original weak coupling, to 30 new networks from the same generator at $\alpha\in\{0,0.25,0.5,1\}$, and to the Reddit network.

\begin{table}[!t]
\caption{Initial-condition cases of experiment E2 (L/H = low/high range).}
\label{tab:cases}
\centering
\footnotesize
\begin{tabular}{@{}lccl@{}}
\hline
Case & $\hat\mu$ & $\hat k$ & Interpretation\\
\hline
PR1 & L & L & sharp communities, few interactions\\
PR2 & L & H & sharp communities, many interactions\\
PR3 & H & L & blurred communities, few interactions\\
PR4 & H & H & blurred communities, many interactions\\
\hline
Case & $\delta c_1,\delta c_2$ & $\delta t$ & Interpretation\\
\hline
ME1 & L, L & L & communities agree on both topics\\
ME2 & H, H & L & communities disagree on both topics\\
ME3 & H, L or L, H & H & disagree on one topic only\\
\hline
\end{tabular}
\end{table}

\paragraph*{Reddit network}
We also use a real network, built from data of the subreddit r/Political\-Compass published by Colacrai et al.~\cite{dataset}. Its users self-report an economic (Left/Centrist/Right) and a social (Lib/Centrist/Auth) position, which we map to $\{1,0,-1\}$ (Left$\,\to1$, Lib$\,\to1$) without adding noise. Two users are connected if they replied to each other, and the number of replies is log-normalized into a weight in $(0,1)$. After keeping the users with at least 10 neighbors and the largest connected component, the network has $n=1{,}462$ users and $12{,}015$ edges (average degree $16.4$).
The data contain no information about cross-topic influence, so we add it synthetically as $A=C_\alpha\otimes W$, with $C_\alpha=\begin{psmallmatrix}1&\alpha\\ \alpha&1\end{psmallmatrix}$ and $\alpha\in\{0,0.25,0.5,0.75,1\}$, which is exactly the setting of Theorem~\ref{thm:uniform}.

\paragraph*{Multidimensional recommender}
The multidimensional recommendation algorithm, or \emph{recommender} (the \emph{network administrator} of~\cite{filter-bubbles}), looks for a matrix $A\in\mathcal S$ that minimizes either the equilibrium disagreement, $f_{\mathrm{NR}}(A)=\Dz[z^*(A)]$, in a non-regularized (NR) version, or $f_{\mathrm{RR}}(A)=\Dz[z^*(A)]+\gamma\|A\|_F^2$, in a regularized (RR) version with $\gamma=0.2$. The feasible set
\begin{equation}\label{eq:feasible}
\begin{split}
\mathcal S=\Big\{A:\ &\|A-A^{(0)}\|_F\le\epsilon\|A^{(0)}\|_F,\\
&\big|d^{[a]}_i-d^{[a](0)}_i\big|\le\tau\, d^{[a](0)}_i\Big\}
\end{split}
\end{equation}
limits how much the recommender can change the network and each user's level of interaction. It is combined with Assumption~\ref{asp:sym} and $w\in[0,1)$, using $\epsilon=0.2$ and $\tau=0.01$. Unlike~\cite{filter-bubbles}, we keep the degrees only approximately fixed and use projected gradient descent (Appendix~\ref{app:exp}). The gradient of $f_{\mathrm{NR}}$ has the closed form
\begin{gather}
\nabla_L f_{\mathrm{NR}}=\tfrac1m\big(2(L+I)^{-1}z^*z^{*\top}-z^*z^{*\top}\big),\label{eq:gradL}\\
\nabla_A f_{\mathrm{NR}}=g\,\one^\top-\nabla_L f_{\mathrm{NR}} ,\label{eq:gradA}
\end{gather}
where $g$ is the vector of diagonal entries of $\nabla_L f_{\mathrm{NR}}$ (because $D_{ii}=\sum_jA_{ij}$), and $\nabla_A f_{\mathrm{RR}}=\nabla_A f_{\mathrm{NR}}+2\gamma A$. Each step is symmetrized and has size $\eta=0.5$ relative to the current iterate, with at most 100 iterations and a stopping tolerance of $10^{-3}$ on the change of $\Dz$. Since the gradient changes every block independently, the structure $C\otimes W$ is not preserved during the optimization.

\section{Empirical Results}\label{sec:results}

\subsection{Convergence (E1)}
In all 100 networks, the simulated social process reached the closed-form equilibrium~\eqref{eq:zeq}, with entry-wise differences below $5\times10^{-5}$, and the distance to $z^*$ decreased at every step (Appendix~\ref{app:exp}, Fig.~\ref{fig:app-conv}). The Euclidean non-monotonicity of Theorem~\ref{thm:conv}(iii) did not appear in the 15 inspected trajectories, which is consistent with the fairly homogeneous degrees within SBM communities.

\subsection{Initial Conditions (E2)}\label{sec:res-ic}

\begin{figure}[!t]
\centering
\includegraphics[width=0.8\textwidth]{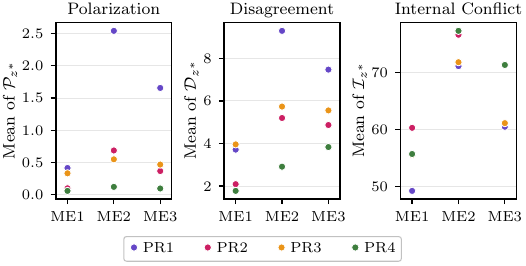}
\caption{Mean equilibrium polarization, disagreement, and internal conflict in E2, over 100 two-topic networks per initial-condition case (Table~\ref{tab:cases}), using a seeded rerun of the original weak-coupling generator (Appendix~\ref{app:exp}).}
\label{fig:ic}
\end{figure}

\paragraph*{Weak coupling}
Fig.~\ref{fig:ic} shows how the initial conditions shape the equilibrium. \emph{Polarization} depends on the combination of structure and opinions: it is high only when communities are sharply separated, with few interactions (PR1), and only when they disagree (ME2 $>$ ME3 $>$ ME1). More interactions (PR2, PR4) or more blurred community boundaries (PR3, PR4) strongly reduce polarization, even when the innate gaps are large. \emph{Disagreement} is ordered almost entirely by the structure (PR4 $<$ PR2 $<$ PR3 $<$ PR1), and in ME1 it splits into two clusters according to the level of interaction. \emph{Internal conflict} follows the opinion cases (highest for ME2) and grows with interaction (PR2, PR4), which pulls expressed opinions further from the innate ones. These results reproduce the one-dimensional intuition that polarization needs both opinion gaps and segregation.

\begin{figure}[!t]
\centering
\includegraphics[width=0.7\textwidth]{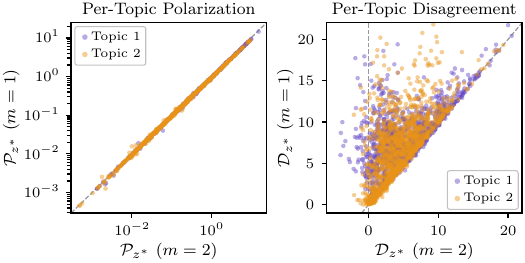}
\caption{Per-topic polarization (left, log scale) and disagreement (right) in E2, at the weakly coupled equilibrium ($m=2$) versus the topic-isolated equilibrium $z^\circ$, for all 2{,}400 network--topic pairs of the 12 cases. Dashed lines mark equality.}
\label{fig:1d}
\end{figure}

The multidimensional effect appears when we compare ME3, where communities agree on one topic and disagree on the other, with ME1 and ME2, where both topics have similar gaps (Appendix~\ref{app:exp}, Fig.~\ref{fig:app-topic}). We measure it with the \emph{topic asymmetry} $|X^{[1]}-X^{[2]}|/(|X^{[1]}|+|X^{[2]}|)$ of each metric $X$, which is $0$ when both topics have the same value and $1$ when all of $X$ is on one topic. In every structural case, the median asymmetry of polarization is $0.46$--$0.82$ in ME3, against at most $0.20$ in ME1 and ME2, so up to $90\%$ of the polarization is on one topic. Internal conflict is also uneven in ME3 ($0.24$--$0.34$, against at most $0.05$), while disagreement, which is a fragile per-topic measure (Remark~\ref{rem:dsplit} and Fig.~\ref{fig:1d}), differs less clearly ($0.20$--$0.67$, against at most $0.23$). A scalar model, or an average over topics, would describe a moderately polarized population and hide that most of the conflict is on a single issue.

Fig.~\ref{fig:1d} compares each network with its topic-isolated counterpart $z^\circ$. As Proposition~\ref{prop:weak} predicts, polarization lies on the diagonal, with a median isolated-to-coupled ratio of $1.00$ and $90\%$ of the ratios in $[0.96,1.03]$. Per-topic disagreement, however, is systematically lower with coupling (median ratio $1.35$, 90th percentile $4.4$), and $4.9\%$ of its values are already zero or negative. Since $z^*$ barely moves, the difference comes from the negative cross-topic terms of Remark~\ref{rem:dsplit}. This is why per-topic disagreement is a fragile measure, as it changes considerably when even very weak cross-topic connections are ignored. Global disagreement, a sum of squares by~\eqref{eq:quad}, is always nonnegative and does not have this problem.

\begin{figure*}[!t]
\centering
\includegraphics[width=\textwidth]{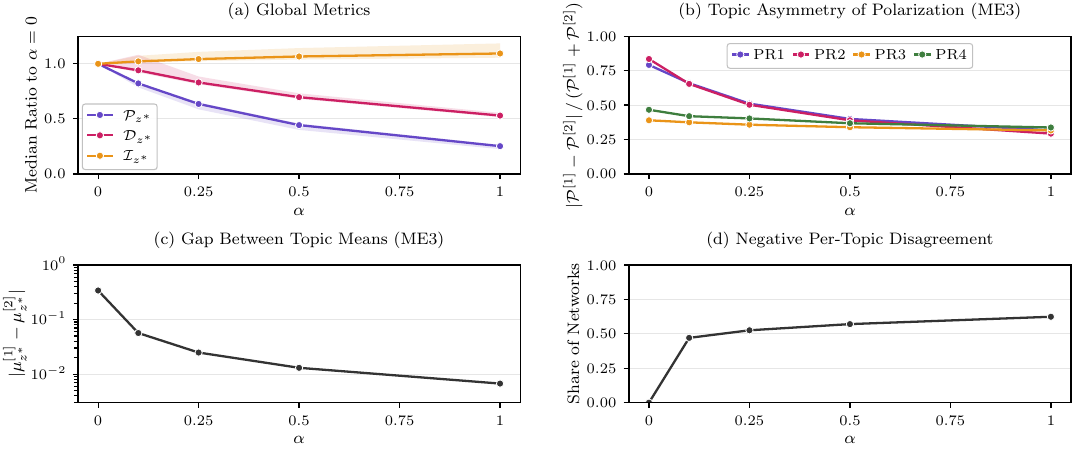}
\caption{Controlled-coupling version of E2, over 1{,}200 two-topic networks (100 per case), each evaluated at $\alpha\in\{0,0.1,0.25,0.5,1\}$ with the graph, innate opinions, and same-topic weights fixed. (a)~Median ratio of global polarization, disagreement, and internal conflict to their values at $\alpha=0$; bands show interquartile ranges. (b)~Topic asymmetry of polarization in case ME3, by structural case. (c)~Median gap between the topic means in case ME3 (log scale). (d)~Share of networks in which at least one topic has negative per-topic disagreement.}
\label{fig:e2c}
\end{figure*}

\paragraph*{Controlled coupling}
Fig.~\ref{fig:e2c} shows the controlled-coupling version of E2, where only the cross-topic weights change (Section~\ref{sec:setup}). Four patterns appear.
(i)~\emph{Coupling depolarizes uniformly.} In Fig.~\ref{fig:e2c}(a), polarization falls with $\alpha$ in every network, to a median of $25\%$ of its decoupled value at $\alpha=1$ ($21$--$27\%$ by structural or opinion case). Disagreement falls more slowly, to $52$--$54\%$, while internal conflict rises by $5$--$14\%$ across structural cases and by $21\%$ for ME3. The relative effect barely depends on the community structure, in agreement with Theorem~\ref{thm:uniform}(a)--(c), although coupling also adds total influence, since every degree grows with $\alpha$.
(ii)~\emph{Conflict spreads across topics.} In Fig.~\ref{fig:e2c}(b), the topic asymmetry of polarization in ME3 starts much higher with sharp communities ($0.79$ in PR1 and $0.84$ in PR2) than with blurred ones, but the four curves meet at $\alpha=1$, between $0.29$ and $0.34$. This is the damping of the contrast modes from Theorem~\ref{thm:uniform}(c).
(iii)~\emph{Topic means align and the budget changes.} In Fig.~\ref{fig:e2c}(c), the median gap $|\mu^{[1]}_{z^*}-\mu^{[2]}_{z^*}|$ in ME3 shrinks from $0.34$ at $\alpha=0$ to $0.06$ at $\alpha=0.1$ and $0.007$ at $\alpha=1$ (Theorems~\ref{thm:means} and~\ref{thm:uniform}(c)). The mean-energy term of Corollary~\ref{cor:budget} becomes nonzero for every $\alpha>0$, with $(\Mz[s]-\Mz[z^*])/\Pz[s]$ having median $0.7\%$ and upper quartile up to $7.6\%$. So even mild coupling changes the conserved budget.
(iv)~\emph{Per-topic disagreement turns negative.} In Fig.~\ref{fig:e2c}(d), the share of networks in which at least one topic has $\mathcal D^{[a]}_{z^*}<0$ jumps from $0$ to $47\%$ at $\alpha=0.1$ and reaches $62\%$ at $\alpha=1$, while global disagreement stays nonnegative. This confirms that per-topic disagreement is an accounting quantity, not a distance (Remark~\ref{rem:dsplit}).

\subsection{Recommendation Algorithm (E3)}\label{sec:res-rec}

\paragraph*{Random networks with weak coupling}
The recommender reduced disagreement in all 15 weakly coupled networks, by up to about $60\%$ (Appendix~\ref{app:exp}, Fig.~\ref{fig:rec-random}). In contrast with the increases of orders of magnitude reported for scalar opinions~\cite{filter-bubbles}, polarization decreased in 12 of the 15 networks, stayed essentially the same in one, and increased in two. Internal conflict absorbed most of the reductions, as the conservation law of Theorem~\ref{thm:var} requires (Appendix~\ref{app:exp}). This comparison has to be read with care, since the optimizer and constraints differ from those of~\cite{filter-bubbles}. The most informative result is the structure of the outliers. In network~13 ($m=5$), polarization rose by $107\%$ (NR) and $283\%$ (RR), and the per-topic analysis shows that the whole increase came from one topic, while the other four stayed close to zero polarization. The filter-bubble effect was therefore topic-specific, which a scalar model cannot represent and a global metric partly hides. Also, unlike in~\cite{filter-bubbles}, regularization did not moderate it.

\begin{figure*}[!t]
\centering
\includegraphics[width=0.75\textwidth]{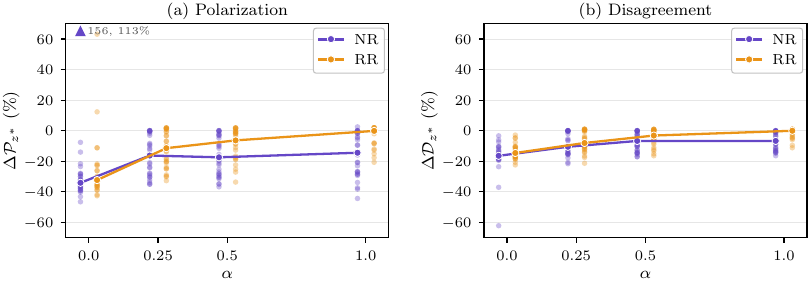}
\caption{Controlled-coupling version of E3, with the recommender applied to 30 SBM networks ($m=2$ to $5$, $n\le400$) at $\alpha\in\{0,0.25,0.5,1\}$ using the monotone optimizer. (a)~Relative change of polarization and (b)~of disagreement per network (dots) with medians (lines), on the same scale. Values outside $\pm70\%$ are marked with a triangle on the border and their values.}
\label{fig:e3c}
\end{figure*}

\paragraph*{Random networks with controlled coupling}
To isolate the effect of coupling, we applied the recommender to 30 new networks, each evaluated at $\alpha\in\{0,0.25,0.5,1\}$ with everything else fixed (Fig.~\ref{fig:e3c}). Since the original optimizer increased disagreement in $13$--$33\%$ of the coupled runs, we used a monotone variant that halves each step until the objective decreases. With it, NR never increased disagreement in the 120 runs (Appendix~\ref{app:exp}). Three results stand out.
(i)~\emph{Coupling removes the filter-bubble outliers.} With independent topics ($\alpha=0$), the recommender lowered polarization in most networks (median $-34\%$), but raised it by $+113\%$ and $+156\%$ in two of them, which is the filter-bubble effect of~\cite{filter-bubbles}. With coupling ($\alpha\ge0.25$), these outliers disappeared. No network gained more than about $2.5\%$ polarization under NR, and the median change stayed between $-14\%$ and $-17\%$. The regularized version behaved in the same way, as its largest increase fell from $+63\%$ at $\alpha=0$ to $+1.9\%$.
(ii)~\emph{Coupling makes the recommender less effective.} The median reduction of disagreement shrank from $16\%$ at $\alpha=0$ to $7\%$ at $\alpha=1$. With regularization at $\alpha=1$, the recommender barely changed the network (median $\Delta\Dz=0.0\%$ and $\Delta\Pz=-0.1\%$).
(iii)~\emph{The released budget goes to internal conflict.} The identity of Corollary~\ref{cor:budget} holds up to rounding errors (below $10^{-12}$) in every run. Internal conflict absorbed $103$--$113\%$ of the released disagreement, polarization gave up a further $3$--$13\%$, and the mean energy carried less than $1\%$.
Together with Theorem~\ref{thm:uniform}, these results suggest that coupling protects against filter bubbles mainly by damping the contrast modes, which are the directions in which a recommender could build topic-specific segregation, rather than by moving the budget into the mean energy.

\begin{figure}[!t]
\centering
\includegraphics[width=0.8\textwidth]{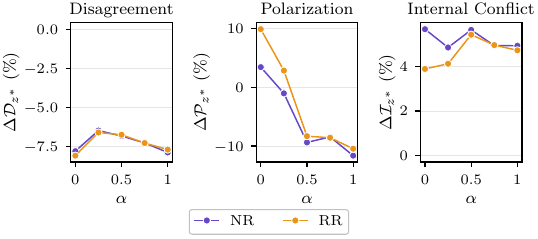}
\caption{Relative change of equilibrium disagreement (left), polarization (middle), and internal conflict (right) on the Reddit network after the recommender, as a function of the cross-topic coupling $\alpha$, for the NR and RR ($\gamma=0.2$) versions.}
\label{fig:rec-reddit}
\end{figure}

\paragraph*{Reddit network}
As in the controlled runs, the Reddit experiment changes only $\alpha$, while the network, the innate opinions, and the optimizer are fixed (Fig.~\ref{fig:rec-reddit}). Disagreement fell by $6$--$8\%$ for every $\alpha$, so the recommender was equally effective at its objective in all cases. However, its side effect on polarization changed sign with coupling. With independent topics ($\alpha=0$), as in the one-dimensional model, the recommender increased polarization by $3.4\%$ (NR) and $9.9\%$ (RR), matching the filter-bubble effect of~\cite{filter-bubbles}. At $\alpha=0.25$, the change was $-1.0\%$ (NR) and $+2.8\%$ (RR), and from $\alpha=0.5$ on, polarization decreased, reaching $-11.6\%$ (NR) and $-10.5\%$ (RR) at $\alpha=1$. These values match~\cite{tellechea-2026}, and the monotone optimizer gives the same picture (Appendix~\ref{app:exp}).
Theorem~\ref{thm:uniform} provides a mechanism for this behavior. Coupling routes part of every reweighting through the common mode, where influence is amplified, and damps the contrast modes, where the recommender could otherwise build segregated, topic-specific clusters. By Corollary~\ref{cor:budget}, the disagreement released by the recommender must go to polarization, internal conflict, or the mean energy. In the random networks above, where the contrast modes are damped, it goes almost entirely to internal conflict. Finally, the per-topic trajectories have the same shape as the global ones, only shifted by the different innate distributions of the two topics, which reflects the shared $W$ (Appendix~\ref{app:exp}).

%% file: sections/discussion.tex
\section{Discussion}\label{sec:discussion}

\paragraph*{Inherited properties from one dimension}
Three properties of the FJ model carry over to coupled topics. The equilibrium exists, is unique, and is reached geometrically. It is also the minimizer of disagreement plus internal conflict. Finally, polarization, disagreement, and internal conflict are still bound together by a conservation law, now with an extra term. Therefore, a recommender that minimizes disagreement can still raise polarization, but only by trading it against the other terms of that law. On decoupled topics, we indeed observe the filter-bubble effect of~\cite{filter-bubbles}, both on Reddit at $\alpha=0$ and as polarization jumps of $+113\%$ and $+156\%$ in two of the 30 random networks.

\paragraph*{New effects of multiple dimensions}
Coupling breaks two invariants of the scalar FJ dynamics. Per-topic means are no longer conserved, but are exchanged across topics according to the transfer law~\eqref{eq:transfer}, and the conservation budget acquires a mean-energy term. Under uniform coupling, polarization splits into a common and a contrast part. The common mode follows an FJ model with stronger influence, so its polarization does not increase with the coupling or the number of topics, while the contrast modes shrink by a factor of at least $\beta$ (Theorem~\ref{thm:uniform}). This leads to the testable prediction that, when people's positions on different topics influence each other, a platform has less power to polarize any single topic. Both controlled-coupling experiments support it, since coupling lowers equilibrium polarization in every structural case, and it removes the polarization jumps that the recommender produces on independent topics. The cost is that coupled networks also give the recommender less room to reduce disagreement. Multiple dimensions also matter for how conflict is measured. Per-topic disagreement is sensitive to even weak cross-topic connections (Section~\ref{sec:res-ic}), and the filter-bubble effect can be confined to a single topic, as in network~13, where global metrics partly hide it.

\paragraph*{Implications for platform design}
Two practical consequences follow from these results. First, evaluations of algorithmic polarization should consider per-topic polarization together with the global metrics, since a recommender can keep the global values modest while increasing polarization on a single topic. Second, platforms have control over the amount of cross-topic influence between their users, which they can use to limit filter bubbles. In our model, showing users their neighbors' opinions on related topics increases the coupling $\alpha$ and damps the contrast modes, the topic-specific differences that a recommender exploits to build filter bubbles.

\paragraph*{Limitations}
Our coupling is nonnegative and interpersonal. Negative cross-topic influence, such as reacting against an out-group's position on a related topic, or the intrapersonal logic matrix of~\cite{parsegov-2015,friedkin-2016}, may create effects that our coupling cannot produce, such as the ideological alignment that emerges in the reinforcement model of~\cite{baumann-2021}. The controlled coupling builds the cross-topic weights from the same-topic ones, and the Reddit network has no observed cross-topic connections, so $\alpha$ is synthetic in all experiments. Also, E2 and the Reddit experiment use two topics, which makes it possible to analyze the interaction between topics closely, but networks with more topics may behave in more complex ways. The recommender uses projected gradient descent with a relaxed degree constraint and a heuristic projection, so it finds improved rather than optimal networks, and it is not directly comparable to~\cite{filter-bubbles}. Finally, Theorem~\ref{thm:uniform} requires uniform coupling, $A=C_\alpha\otimes W$, and extending it to heterogeneous couplings is left for future work.

\section{Conclusion}\label{sec:conclusion}
In this paper, we introduced a multidimensional Friedkin--Johnsen model with interpersonal cross-topic influence, extending the main theory behind one-dimensional analyses of polarization and filter bubbles: convergence, the equilibrium as a minimizer, and the conservation law. We also identified mechanisms with no scalar counterpart: the transfer of mean opinion across topics, a mean-energy term in the conservation law, and a decomposition of polarization into common and contrast modes, which explains why coupling reduces it. Our experiments on 2{,}545 synthetic networks and a Reddit network show three things. First, the topic structure of the innate opinions determines where conflict concentrates, and per-topic disagreement is a fragile measure. Second, cross-topic coupling depolarizes the equilibrium and removes the filter-bubble effect of a recommender that minimizes disagreement. Third, on Reddit, coupling turns the recommender's amplification of polarization into a reduction. Natural next steps are multidimensional datasets with observed cross-topic interactions, negative coupling, and recommenders designed explicitly for per-topic polarization targets.

\section*{Acknowledgments}
This article builds on the M.Sc. thesis of the first author~\cite{tellechea-2026}. It was partially funded by the National Center for Artificial Intelligence CENIA FB210017, Basal ANID.

%% file: sections/app-proofs.tex
\section{Proofs}\label{app:proofs}

In this appendix, we prove all the results of Section~\ref{sec:theory}. First, we present four auxiliary lemmas (Appendix~\ref{app:prelim}), and then we prove the main results in the same order in which they appear. Each proof starts with a short summary of its idea.

\subsection{Preliminaries}\label{app:prelim}

\paragraph*{Norms}
For $x\in\R^N$ we write $\|x\|=\|x\|_2=(\sum_kx_k^2)^{1/2}$ and $\|x\|_\infty=\max_k|x_k|$. For a symmetric positive definite matrix $H$ we write $\|x\|_H=(x^\top Hx)^{1/2}$. For a matrix $X$, $\|X\|_\infty=\max_k\sum_l|X_{kl}|$ is the operator norm induced by $\|\cdot\|_\infty$ (the largest absolute row sum), and $\|X\|_2$ is the operator norm induced by $\|\cdot\|_2$ (the largest singular value). Every induced norm bounds the spectral radius, that is, $\rho(X)\le\|X\|$. For a symmetric matrix, $\|X\|_2=\rho(X)$. We index the $mn$ coordinates of $\R^{mn}$ by pairs $(i,a)$, meaning user $i$ on topic $a$.

\begin{lemma}[Diagonal dominance; Varah bound]\label{lem:varah}
Let $K\in\R^{N\times N}$ have positive row margins $r_k=|K_{kk}|-\sum_{l\neq k}|K_{kl}|>0$ for all $k$. Then $K$ is invertible and $\|K^{-1}\|_\infty\le1/\min_kr_k$. Equivalently, $\|K^{-1}y\|_\infty\le\|y\|_\infty/\min_kr_k$ for every $y$.
\end{lemma}
\begin{IEEEproof}
Let $Kx=y$ and choose $k$ with $|x_k|=\|x\|_\infty$. Row $k$ of $Kx=y$ gives $K_{kk}x_k=y_k-\sum_{l\neq k}K_{kl}x_l$. Taking absolute values and using $|x_l|\le|x_k|$,
\[
|K_{kk}|\,|x_k|\le|y_k|+\Big(\sum_{l\neq k}|K_{kl}|\Big)|x_k| .
\]
Rearranging gives $r_k|x_k|\le|y_k|\le\|y\|_\infty$, hence $\|x\|_\infty\le\|y\|_\infty/r_k\le\|y\|_\infty/\min_lr_l$. With $y=0$ this forces $x=0$, so $K$ is injective and therefore invertible. The bound on $\|K^{-1}\|_\infty$ is the same inequality written for $x=K^{-1}y$.
\end{IEEEproof}

\begin{lemma}[Quadratic form of $L$]\label{lem:quad}
Under Assumption~\ref{asp:sym}, identity~\eqref{eq:quad} holds for every $z\in\R^{mn}$, that is,
\[
z^\top Lz=\tfrac12\textstyle\sum_{i,j=1}^n\sum_{a,b=1}^mw^{[a,b]}_{i,j}\big(z^{[a]}_i-z^{[b]}_j\big)^2 .
\]
\end{lemma}
\begin{IEEEproof}
\emph{Idea:} expand the square and recognize the degrees.
Expanding $(z^{[a]}_i-z^{[b]}_j)^2=(z^{[a]}_i)^2-2z^{[a]}_iz^{[b]}_j+(z^{[b]}_j)^2$ splits the right-hand side into three sums:
\begin{align*}
T_1&=\tfrac12\textstyle\sum_{i,a}(z^{[a]}_i)^2\sum_{j,b}w^{[a,b]}_{i,j},\\
T_2&=\tfrac12\textstyle\sum_{j,b}(z^{[b]}_j)^2\sum_{i,a}w^{[a,b]}_{i,j},\\
T_3&=-\textstyle\sum_{i,j,a,b}w^{[a,b]}_{i,j}\,z^{[a]}_iz^{[b]}_j .
\end{align*}
By the degree definition~\eqref{eq:deg}, the inner sum in $T_1$ is $d^{[a]}_i$, so $T_1=\frac12\sum_{i,a}d^{[a]}_i(z^{[a]}_i)^2$.
In $T_2$, Assumption~\ref{asp:sym} gives $w^{[a,b]}_{i,j}=w^{[b,a]}_{j,i}$, so the inner sum is $\sum_{i,a}w^{[b,a]}_{j,i}=d^{[b]}_j$. Renaming $(j,b)\to(i,a)$ gives $T_2=T_1$.
Finally, $T_3=-z^\top Az$ because $(Az)_{(i,a)}=\sum_{j,b}w^{[a,b]}_{i,j}z^{[b]}_j$. Hence
\begin{align*}
T_1+T_2+T_3&=\textstyle\sum_{i,a}d^{[a]}_i(z^{[a]}_i)^2-z^\top Az\\
&=z^\top Dz-z^\top Az=z^\top Lz .
\end{align*}
\end{IEEEproof}

\begin{lemma}[Basic properties of $L$]\label{lem:L}
Under Assumptions~\ref{asp:sym}--\ref{asp:self}:
(a)~$L$ is symmetric;
(b)~$L\one_{mn}=0$ and $\one_{mn}^\top L=0$;
(c)~$L\succeq0$;
(d)~$L+I\succ0$, every eigenvalue of $L+I$ is at least $1$, and $L+I$ is invertible;
(e)~every row of $L+I$ has margin exactly $1$ in the sense of Lemma~\ref{lem:varah}, so $\|(L+I)^{-1}\|_\infty\le1$.
\end{lemma}
\begin{IEEEproof}
(a)~$A$ is symmetric by Assumption~\ref{asp:sym} and $D$ is diagonal, so $L=D-A$ is symmetric.
(b)~Row $(i,a)$ of $L\one$ equals $d^{[a]}_i-\sum_{j,b}w^{[a,b]}_{i,j}=0$ by~\eqref{eq:deg}. Transposing and using (a) gives $\one^\top L=(L\one)^\top=0$.
(c)~By Lemma~\ref{lem:quad}, $z^\top Lz$ is a sum of nonnegative weights times squares, so it is nonnegative for every $z$.
(d)~For any unit vector $v$, $v^\top(L+I)v=v^\top Lv+1\ge1$. Since $L+I$ is symmetric, its smallest eigenvalue equals $\min_{\|v\|=1}v^\top(L+I)v\ge1$, so it is invertible.
(e)~Row $(i,a)$ of $L+I$ has diagonal entry $1+d^{[a]}_i$ (recall $w^{[a,a]}_{i,i}=0$ by Assumption~\ref{asp:self}) and off-diagonal entries $-w^{[a,b]}_{i,j}$, whose absolute values sum to $d^{[a]}_i$. The margin is therefore $1+d^{[a]}_i-d^{[a]}_i=1$. Lemma~\ref{lem:varah} gives the norm bound.
\end{IEEEproof}

\begin{lemma}[Column sums of the blocks of $L$]\label{lem:colsum}
Let $c^{[a,b]}_j=\sum_iw^{[a,b]}_{i,j}$. Under Assumption~\ref{asp:sym}, for every user $j$,
\[
\big(\one_n^\top L^{[a,b]}\big)_j=
\begin{cases}
\sum_{b'\neq a}c^{[a,b']}_j, & b=a,\\[2pt]
-\,c^{[a,b]}_j, & b\neq a.
\end{cases}
\]
\end{lemma}
\begin{IEEEproof}
For $b\neq a$, $L^{[a,b]}=-A^{[a,b]}$, and the $j$-th column sum of $A^{[a,b]}$ is $\sum_iw^{[a,b]}_{i,j}=c^{[a,b]}_j$.
For $b=a$, $L^{[a,a]}=D^{[a]}-A^{[a,a]}$. The $j$-th column sum of $D^{[a]}$ is $d^{[a]}_j$, and that of $A^{[a,a]}$ is $\sum_iw^{[a,a]}_{i,j}=\sum_iw^{[a,a]}_{j,i}=c^{[a,a]}_j$, where we used the symmetry of each block. By~\eqref{eq:deg}, $d^{[a]}_j=\sum_{b'}\sum_iw^{[a,b']}_{j,i}=\sum_{b'}c^{[a,b']}_j$, again by block symmetry. Subtracting leaves $\sum_{b'\neq a}c^{[a,b']}_j$.
\end{IEEEproof}

\subsection{Proof of Theorem~\ref{thm:conv}}

\emph{Idea:} the error obeys a linear recursion $e^{(t)}=Me^{(t-1)}$. The matrix $M$ is a contraction in $\|\cdot\|_\infty$ because each row is a weighted average with weight $1/(1+d)$ left for the innate opinion. It is also a contraction in the degree-weighted norm because it is similar to a symmetric matrix with the same spectral radius.

\emph{(i)} Lemma~\ref{lem:L}(a)--(d) gives the properties of $L$ and the invertibility of $L+I$. A vector $z$ is a fixed point of~\eqref{eq:update_full} if and only if $z=(D+I)^{-1}(s+Az)$. Multiplying by $D+I$ gives $(D+I)z=s+Az$, i.e., $(D-A+I)z=s$, i.e., $(L+I)z=s$, whose unique solution is $z^*=(L+I)^{-1}s$.

\emph{(ii) Error recursion.} Writing~\eqref{eq:update_full} for $z^{(t)}$ and the fixed-point equation for $z^*$ and subtracting,
\begin{align*}
z^{(t)}-z^*&=(D+I)^{-1}\big(s+Az^{(t-1)}\big)\\
&\quad-(D+I)^{-1}\big(s+Az^*\big)\\
&=M\big(z^{(t-1)}-z^*\big),
\end{align*}
so $e^{(t)}=Me^{(t-1)}$ and, by induction, $e^{(t)}=M^te^{(0)}$.

\emph{Contraction in $\|\cdot\|_\infty$.} Entry $\big((i,a),(j,b)\big)$ of $M$ is $w^{[a,b]}_{i,j}/(1+d^{[a]}_i)\ge0$. Row $(i,a)$ therefore sums to $d^{[a]}_i/(1+d^{[a]}_i)$, and
\[
\|M\|_\infty=\max_{i,a}\frac{d^{[a]}_i}{1+d^{[a]}_i}=\rho_{\max}<1 ,
\]
where $\rho_{\max}<1$ because degrees are finite. Hence $\|e^{(t)}\|_\infty\le\|M\|_\infty\|e^{(t-1)}\|_\infty=\rho_{\max}\|e^{(t-1)}\|_\infty$, and iterating gives $\|e^{(t)}\|_\infty\le\rho_{\max}^t\|e^{(0)}\|_\infty\to0$.

\emph{Contraction in $\|\cdot\|_{D+I}$.} Let $H=D+I$, a positive diagonal matrix with square root $H^{1/2}$. Define
\[
S=H^{1/2}MH^{-1/2}=H^{1/2}H^{-1}AH^{-1/2}=H^{-1/2}AH^{-1/2}.
\]
Because $A$ is symmetric, $S$ is symmetric. Because $S$ is similar to $M$, both have the same eigenvalues, so $\|S\|_2=\rho(S)=\rho(M)\le\|M\|_\infty=\rho_{\max}$. Now use $\|x\|_H=\|H^{1/2}x\|_2$:
\begin{align*}
\|e^{(t)}\|_H&=\|H^{1/2}Me^{(t-1)}\|_2=\|S\,H^{1/2}e^{(t-1)}\|_2\\
&\le\|S\|_2\,\|H^{1/2}e^{(t-1)}\|_2=\rho(M)\,\|e^{(t-1)}\|_H .
\end{align*}

\emph{Successive updates.} Subtracting~\eqref{eq:update_full} at times $t+1$ and $t$ gives $z^{(t+1)}-z^{(t)}=M\big(z^{(t)}-z^{(t-1)}\big)$, the same recursion, so the same two contractions apply.

\emph{(iii)} A counterexample with $m=1$ is given in Appendix~\ref{app:counterexample}. To obtain one for any $m\ge2$, take $m$ uncoupled copies of it. Every topic then evolves exactly as the $m=1$ example, so the Euclidean error, whose square is the sum of the squared per-topic errors, increases as well. Adding cross-topic weights $\delta>0$ on the existing edges keeps Assumptions~\ref{asp:sym}--\ref{asp:self}. Since $e^{(0)}$ and $e^{(1)}=Me^{(0)}$ depend continuously on $\delta$, the strict inequality $\|e^{(1)}\|_2>\|e^{(0)}\|_2$ persists for small enough $\delta$.
\hfill\IEEEQED

\emph{Why the Euclidean norm can fail.} We only know that $\|e^{(1)}\|_2\le\|M\|_2\|e^{(0)}\|_2$, and $\|M\|_2$, the largest singular value of $M$, can exceed $\rho(M)$ when $M$ is not symmetric. Intuitively, in the star graph of Appendix~\ref{app:counterexample}, the error of the hub is copied, with a weight close to $1/2$, to every leaf in a single step. Then, a single large error becomes many moderate ones, which increases the sum of squares, even though the error shrinks in the weighted norm.

\subsection{Proof of Theorem~\ref{thm:var} and Corollary~\ref{cor:budget}}

\emph{Idea:} disagreement plus internal conflict is a strictly convex quadratic whose stationarity condition is exactly the equilibrium equation. Substituting $s=(L+I)z^*$ into the quadratic forms produces the conservation laws.

\emph{(i)} By the definitions~\eqref{eq:D}--\eqref{eq:I},
\[
E(z):=\Dz+\Iz=\tfrac1m\big(z^\top Lz+(z-s)^\top(z-s)\big).
\]
Using $\nabla_z(z^\top Lz)=2Lz$ for symmetric $L$ and $\nabla_z\|z-s\|^2=2(z-s)$,
\begin{align*}
\nabla E(z)&=\tfrac2m\big(Lz+z-s\big)=\tfrac2m\big((L+I)z-s\big),\\
\nabla^2E(z)&=\tfrac2m(L+I).
\end{align*}
The Hessian is positive definite by Lemma~\ref{lem:L}(d), so $E$ is strictly convex. A strictly convex differentiable function has at most one stationary point, and that point is its global minimizer. Setting $\nabla E=0$ gives $(L+I)z=s$, whose unique solution is $z^*$.

\emph{(ii)} Two identities follow from $s=(L+I)z^*$. Writing $z=z^*$ for brevity,
\begin{equation}\label{eqa:zs}
z^\top s=z^\top(L+I)z=z^\top Lz+\|z\|^2 ,
\end{equation}
and $\|z-s\|^2=\|z\|^2-2z^\top s+\|s\|^2$. Multiply the left-hand side of (ii) by $m$ and expand each term:
\begin{align*}
m\breve{\mathcal P}_z&=\|z\|^2,\qquad
2m\Dz=2z^\top Lz,\\
m\Iz&=\|z\|^2-2z^\top s+\|s\|^2 .
\end{align*}
Adding them and replacing $z^\top s$ using~\eqref{eqa:zs},
\begin{align*}
&\|z\|^2+2z^\top Lz+\|z\|^2-2\big(z^\top Lz+\|z\|^2\big)+\|s\|^2\\
&\qquad=\|s\|^2 .
\end{align*}
Dividing by $m$ gives (ii).

\emph{(iii)} Fix a topic $a$ and write $z^{[a]}=\bar z^{[a]}+\mu^{[a]}_z\one_n$, where $\bar z^{[a]}$ has zero sum. The cross term $2\mu^{[a]}_z\one^\top\bar z^{[a]}$ vanishes, so
\[
\|z^{[a]}\|^2=\|\bar z^{[a]}\|^2+n\big(\mu^{[a]}_z\big)^2 .
\]
Summing over $a$ and dividing by $m$ gives $\breve{\mathcal P}_z=\Pz+\frac nm\sum_a(\mu^{[a]}_z)^2=\Pz+\Mz$. This is a Pythagoras decomposition into ``spread'' and ``location'' parts. Substituting it into (ii) gives (iii).

\emph{Corollary~\ref{cor:budget}.} The decomposition used in (iii) also holds for $s$, so $\frac1m\|s\|^2=\Pz[s]+\Mz[s]$. Substituting into (iii) and moving $\Mz[z^*]$ to the right gives~\eqref{eq:budget}. If $m=1$, then $\one^\top L=0$ (Lemma~\ref{lem:L}(b)), so $\one^\top s=\one^\top(L+I)z^*=\one^\top z^*$, i.e., $\mu_{z^*}=\mu_s$, and the bracket in~\eqref{eq:budget} vanishes. For decoupled topics, apply the same argument to each topic (see the decoupled case in the proof of Theorem~\ref{thm:means}).
\hfill\IEEEQED

\subsection{Proof of Theorem~\ref{thm:means}}

\emph{Idea:} sum the equilibrium equation over users. Column sums of $L$ vanish in total, which conserves the global mean, but not block by block, which lets mean opinion move between topics.

\emph{(i)} Multiply $(L+I)z^*=s$ on the left by $\one_{mn}^\top$. Since $\one^\top L=0$ (Lemma~\ref{lem:L}(b)), $\one^\top z^*=\one^\top s$. The sum of all entries of a stacked vector equals $n\sum_a\mu^{[a]}$, so $\sum_a\mu^{[a]}_{z^*}=\sum_a\mu^{[a]}_s$.

\emph{(ii)} Write $z=z^*$. Block row $a$ of $(L+I)z=s$ reads $\sum_bL^{[a,b]}z^{[b]}+z^{[a]}=s^{[a]}$, i.e.,
\[
s^{[a]}-z^{[a]}=L^{[a,a]}z^{[a]}+\textstyle\sum_{b\neq a}L^{[a,b]}z^{[b]} .
\]
Multiply by $\frac1n\one_n^\top$. The left-hand side becomes $\mu^{[a]}_s-\mu^{[a]}_z$. By Lemma~\ref{lem:colsum}, the right-hand side becomes
\begin{align*}
&\tfrac1n\textstyle\sum_j\Big(\sum_{b\neq a}c^{[a,b]}_j\Big)z^{[a]}_j-\tfrac1n\sum_{b\neq a}\sum_jc^{[a,b]}_jz^{[b]}_j\\
&\qquad=\tfrac1n\textstyle\sum_{b\neq a}\sum_jc^{[a,b]}_j\big(z^{[a]}_j-z^{[b]}_j\big).
\end{align*}
Rearranging gives~\eqref{eq:transfer}. As a consistency check, summing~\eqref{eq:transfer} over $a$ recovers (i), since the term for the pair $(a,b)$ and the term for $(b,a)$ cancel, as $c^{[a,b]}_j=c^{[b,a]}_j$ (Assumption~\ref{asp:sym}) while $z^{[a]}_j-z^{[b]}_j$ changes sign.

\emph{Decoupled topics.} If every off-diagonal block vanishes, then $L=\diag(L^{[1,1]},\dots,L^{[m,m]})$ and each $L^{[a,a]}$ is an ordinary weighted Laplacian on $n$ users. The equilibrium equations separate into $m$ independent FJ systems $(L^{[a,a]}+I)z^{[a]}=s^{[a]}$, and all $c^{[a,b]}_j=0$ for $b\neq a$, so~\eqref{eq:transfer} gives $\mu^{[a]}_{z^*}=\mu^{[a]}_s$ for every $a$. Hence $\Mz[z^*]=\Mz[s]$.
\hfill\IEEEQED

\subsection{Mode Decomposition for Kronecker Coupling}

Theorem~\ref{thm:uniform} is a special case of a more general decomposition. Let $A=C\otimes W$, where $W$ is as in Section~\ref{sec:theory} and $C\in\R^{m\times m}$ is symmetric and nonnegative, with constant row sums $\kappa$ and eigenpairs $(\lambda_k,u_k)$, where $u_1=\one_m/\sqrt m$ and $\lambda_1=\kappa$.

\begin{lemma}[Mode decomposition]\label{lem:modes}
Let $K_k=\lambda_k\Lw+(\kappa-\lambda_k)\Dw$. Then $L=\sum_k(u_ku_k^\top)\otimes K_k$, each $I+K_k$ is positive definite, and
\begin{equation}\label{eq:modes}
z^*=\sum_{k=1}^m\big(u_ku_k^\top\otimes(I_n+K_k)^{-1}\big)s .
\end{equation}
\end{lemma}

\emph{Idea:} when $A=C\otimes W$ and the rows of $C$ have equal sums, both $D$ and $A$ are diagonalized in the topic coordinates by the eigenvectors of $C$. The $mn$-dimensional problem then splits into $m$ independent $n$-dimensional problems, one per eigenvector of $C$.

\emph{Step 1: the degree matrix.} Entry $(i,j)$ of block $(a,b)$ of $C\otimes W$ is $C_{ab}W_{ij}$. Therefore
\begin{align*}
d^{[a]}_i&=\textstyle\sum_b\sum_jC_{ab}W_{ij}\\
&=\Big(\textstyle\sum_bC_{ab}\Big)\Big(\textstyle\sum_jW_{ij}\Big)=\kappa\,(\Dw)_{ii},
\end{align*}
so every topic block of $D$ equals $\kappa\Dw$, i.e., $D=I_m\otimes\kappa\Dw$.

\emph{Step 2: spectral decomposition of $C$.} $C$ is real and symmetric, so it has an orthonormal eigenbasis $u_1,\dots,u_m$ with $C=\sum_k\lambda_ku_ku_k^\top$ and $I_m=\sum_ku_ku_k^\top$. Because every row of $C$ sums to $\kappa$, $C\one_m=\kappa\one_m$, so we may take $u_1=\one_m/\sqrt m$ and $\lambda_1=\kappa$.

\emph{Step 3: block diagonalization of $L$.} Using bilinearity of the Kronecker product, $(\sum_kX_k)\otimes Y=\sum_k(X_k\otimes Y)$,
\begin{align*}
L&=D-C\otimes W\\
&=\Big(\textstyle\sum_ku_ku_k^\top\Big)\otimes\kappa\Dw-\Big(\textstyle\sum_k\lambda_ku_ku_k^\top\Big)\otimes W\\
&=\textstyle\sum_ku_ku_k^\top\otimes\big(\kappa\Dw-\lambda_kW\big).
\end{align*}
Since $W=\Dw-\Lw$, we get $\kappa\Dw-\lambda_kW=\lambda_k\Lw+(\kappa-\lambda_k)\Dw=K_k$.

\emph{Step 4: each $K_k$ is positive semidefinite.} By Gershgorin's theorem every eigenvalue of the nonnegative matrix $C$ satisfies $|\lambda_k|\le\max_a\sum_bC_{ab}=\kappa$. Recall that $\Lw\succeq0$, $\Dw\succeq0$, and that the \emph{signless Laplacian} satisfies
\[
x^\top(\Dw+W)x=\tfrac12\textstyle\sum_{i,j}W_{ij}(x_i+x_j)^2\ge0
\]
(the proof is that of Lemma~\ref{lem:quad} with a plus sign). If $\lambda_k\ge0$, then $K_k=\lambda_k\Lw+(\kappa-\lambda_k)\Dw$ is a sum of positive semidefinite matrices with nonnegative coefficients. If $\lambda_k<0$, then $K_k=\kappa\Dw+|\lambda_k|W=(\kappa-|\lambda_k|)\Dw+|\lambda_k|(\Dw+W)\succeq0$. In both cases $I+K_k\succ0$.

\emph{Step 5: the inverse.} Let $P_k=u_ku_k^\top$. These are orthogonal projectors with $P_kP_l=0$ for $k\neq l$ and $\sum_kP_k=I_m$. Hence $L+I=\sum_kP_k\otimes(I+K_k)$. By the mixed-product rule $(X\otimes Y)(X'\otimes Y')=XX'\otimes YY'$,
\begin{align*}
&\Big(\textstyle\sum_kP_k\otimes(I+K_k)\Big)\Big(\sum_lP_l\otimes(I+K_l)^{-1}\Big)\\
&\qquad=\textstyle\sum_kP_k\otimes I_n=I_{mn}.
\end{align*}
Thus $(L+I)^{-1}=\sum_kP_k\otimes(I+K_k)^{-1}$, and applying it to $s$ gives~\eqref{eq:modes}.
\hfill\IEEEQED

\subsection{Proof of Theorem~\ref{thm:uniform}}

\emph{Idea:} for uniform coupling, $C_\alpha$ has only two distinct eigenvalues, one for the common mode and one shared by all contrast modes. Lemma~\ref{lem:modes} then has two terms, one per mode, and part (a) shows that polarization splits along the same two modes.

\emph{Eigenstructure of $C_\alpha$.} $C_\alpha\one=(1-\alpha)\one+\alpha m\one=\kappa\one$ with $\kappa=1+(m-1)\alpha$. For $v\perp\one$, $C_\alpha v=(1-\alpha)v+\alpha\one(\one^\top v)=(1-\alpha)v$. Let $Q_1=\frac1m\one\one^\top$ (projection onto $\one$) and $Q_\perp=I_m-Q_1$. Grouping the $m-1$ equal eigenvalues, Lemma~\ref{lem:modes} gives
\[
z^*=\big(Q_1\otimes(I+\kappa\;\!\Lw)^{-1}\big)s+\big(Q_\perp\otimes(I+K_\perp)^{-1}\big)s ,
\]
with $K_\perp=(1-\alpha)\Lw+(\kappa-(1-\alpha))\Dw=(1-\alpha)\Lw+m\;\!\alpha\;\!\Dw$. Block $a$ of $(Q_1\otimes I)s$ is $\frac1m\sum_bs^{[b]}=\hat s$, the same for every $a$, and block $a$ of $(Q_\perp\otimes I)s$ is $s^{[a]}-\hat s=\tilde s^{[a]}$. Therefore
\begin{equation}\label{eq:zmodes}
z^{*[a]}=(I+\kappa\;\!\Lw)^{-1}\hat s+(I+K_\perp)^{-1}\tilde s^{[a]}.
\end{equation}

\emph{(a)} Let $z\in\R^{mn}$. By definition $z^{[a]}=\hat z+\tilde z^{[a]}$, and $\sum_a\tilde z^{[a]}=\sum_az^{[a]}-m\hat z=0$. Since $\Pz^{[a]}=\|\Pi z^{[a]}\|^2$ and $\Pi$ is linear,
\begin{align*}
\Pz&=\tfrac1m\textstyle\sum_a\|\Pi\hat z+\Pi\tilde z^{[a]}\|^2\\
&=\|\Pi\hat z\|^2+\tfrac2m(\Pi\hat z)^\top\Pi\textstyle\sum_a\tilde z^{[a]}+\tfrac1m\sum_a\|\Pi\tilde z^{[a]}\|^2\\
&=\hat{\mathcal P}_z+\tfrac1m\textstyle\sum_a\tilde{\mathcal P}^{[a]}_z ,
\end{align*}
because the middle term vanishes.

\emph{(b)} Average~\eqref{eq:zmodes} over $a$. The second term averages to $(I+K_\perp)^{-1}\frac1m\sum_a\tilde s^{[a]}=0$, which leaves $\hat z^*=(I+\kappa\;\!\Lw)^{-1}\hat s$. For the monotonicity, $\Lw$ is symmetric and positive semidefinite, so it has an orthonormal eigenbasis $\varphi_1,\dots,\varphi_n$ with eigenvalues $\theta_k\ge0$, and since $\Lw\one=0$ we can take $\varphi_1=\one/\sqrt n$. Then $(I+\kappa\;\!\Lw)^{-1}\varphi_k=(1+\kappa\theta_k)^{-1}\varphi_k$. Expanding $\hat s=\sum_k\langle\hat s,\varphi_k\rangle\varphi_k$, $\Pi$ removes exactly the $\varphi_1$ component, so
\[
\hat{\mathcal P}_{z^*}=\textstyle\sum_{k\ge2}(1+\kappa\theta_k)^{-2}\langle\hat s,\varphi_k\rangle^2 .
\]
Each term is a nonnegative constant times $(1+\kappa\theta_k)^{-2}$, which does not increase as $\kappa$ grows (it is constant if $\theta_k=0$ and strictly decreasing otherwise). Since $\kappa=1+(m-1)\alpha$ is nondecreasing in both $\alpha$ and $m$, $\hat{\mathcal P}_{z^*}$ is nonincreasing in both, for a fixed $\hat s$.

\emph{(c)} Subtracting (b) from~\eqref{eq:zmodes} gives $\tilde z^{*[a]}=(I+K_\perp)^{-1}\tilde s^{[a]}$, which is~\eqref{eq:contrast}. For the $\infty$-norm bound we apply Lemma~\ref{lem:varah} to $I+K_\perp$. Writing $d_i=(\Dw)_{ii}$, row $i$ has diagonal entry $1+(1-\alpha)d_i+m\;\!\alpha\;\!d_i$ and off-diagonal entries $-(1-\alpha)W_{ij}$, whose absolute values sum to $(1-\alpha)d_i$. The margin is therefore $1+m\;\!\alpha\;\!d_i\ge1+m\;\!\alpha\;\!d_{\min}=\beta$, and $\|\tilde z^{*[a]}\|_\infty\le\|\tilde s^{[a]}\|_\infty/\beta$.

For polarization, we use the Euclidean norm instead. $I+K_\perp$ is symmetric, $\Lw\succeq0$, and $\Dw\succeq d_{\min}I$, so for every $x\in\R^n$
\begin{align*}
x^\top(I+K_\perp)x&=\|x\|^2+(1-\alpha)\,x^\top\Lw x+m\alpha\,x^\top\Dw x\\
&\ge\|x\|^2+m\;\!\alpha\;\!d_{\min}\|x\|^2=\beta\|x\|^2 .
\end{align*}
Hence every eigenvalue of $I+K_\perp$ is at least $\beta$, so $\|(I+K_\perp)^{-1}\|_2\le1/\beta$ and $\|\tilde z^{*[a]}\|\le\|\tilde s^{[a]}\|/\beta$. Since $\Pi$ is an orthogonal projection, $\|\Pi x\|\le\|x\|$, and therefore $\tilde{\mathcal P}^{[a]}_{z^*}=\|\Pi\tilde z^{*[a]}\|^2\le\|\tilde z^{*[a]}\|^2\le\|\tilde s^{[a]}\|^2/\beta^2$.

For the means, $\mu^{[a]}_{z^*}=\frac1n\one^\top\hat z^*+\frac1n\one^\top\tilde z^{*[a]}$, and the first term is the same for all topics. Hence
\begin{align*}
\big|\mu^{[a]}_{z^*}-\mu^{[b]}_{z^*}\big|&=\big|\tfrac1n\one^\top\big(\tilde z^{*[a]}-\tilde z^{*[b]}\big)\big|\\
&\le\|\tilde z^{*[a]}\|_\infty+\|\tilde z^{*[b]}\|_\infty\le\frac{\|\tilde s^{[a]}\|_\infty+\|\tilde s^{[b]}\|_\infty}{\beta} .
\end{align*}

Finally, applying (a) at $z^*$ and bounding each of the $m$ contrast terms with (c) gives $\Pz[z^*]\le\hat{\mathcal P}_{z^*}+\frac{1}{m\beta^2}\sum_a\|\tilde s^{[a]}\|^2$.
\hfill\IEEEQED

\subsection{Proof of Proposition~\ref{prop:weak}}

\emph{Idea:} write the coupled equilibrium as a perturbation of the topic-isolated one. The perturbing matrix has $\infty$-norm $\kappa_\times$, and the inverse of $L+I$ has $\infty$-norm at most one.

Let $L_{\mathrm{blk}}=\diag(L^{[1,1]},\dots,L^{[m,m]})$ and $L_\times=L-L_{\mathrm{blk}}$, the matrix holding only the off-diagonal blocks $-A^{[a,b]}$. By definition $(L_{\mathrm{blk}}+I)z^{\circ}=s$. Then
\[
(L+I)\big(z^*-z^{\circ}\big)=s-(L_{\mathrm{blk}}+I)z^{\circ}-L_\times z^{\circ}=-L_\times z^{\circ} .
\]
Taking $\infty$-norms and using Lemma~\ref{lem:L}(e),
\[
\|z^*-z^{\circ}\|_\infty\le\|(L+I)^{-1}\|_\infty\,\|L_\times\|_\infty\,\|z^{\circ}\|_\infty\le\kappa_\times\|z^{\circ}\|_\infty,
\]
since row $(i,a)$ of $L_\times$ has absolute sum $\sum_{b\neq a}\sum_jw^{[a,b]}_{i,j}\le\kappa_\times$.

To bound $\|z^{\circ}\|_\infty$, note that row $i$ of $L^{[a,a]}+I$ has diagonal $1+d^{[a]}_i$ and off-diagonal absolute sum $\sum_jw^{[a,a]}_{i,j}\le d^{[a]}_i$, so its margin is at least $1$. Lemma~\ref{lem:varah} gives $\|z^{\circ[a]}\|_\infty\le\|s^{[a]}\|_\infty\le1$.

For polarization, $\sqrt{\mathcal P^{[a]}_z}=\|\Pi z^{[a]}\|_2$, where $\Pi$ is the centering matrix of Theorem~\ref{thm:uniform}. The reverse triangle inequality, $\|\Pi\|_2=1$, and the fact that every entry of $z^{*[a]}-z^{\circ[a]}$ is at most $\kappa_\times$ in absolute value give
\begin{align*}
\Big|\sqrt{\mathcal P^{[a]}_{z^*}}-\sqrt{\mathcal P^{[a]}_{z^{\circ}}}\Big|
&\le\|\Pi(z^{*[a]}-z^{\circ[a]})\|_2\\
&\le\|z^{*[a]}-z^{\circ[a]}\|_2\le\sqrt n\,\kappa_\times .
\end{align*}
\hfill\IEEEQED

\section{Counterexample to Euclidean Monotonicity}\label{app:counterexample}
This example shows that the Euclidean distance to the equilibrium can increase during the social process (Theorem~\ref{thm:conv}(iii)). Take $m=1$, a star with center $0$ and leaves $1,\dots,6$, all edge weights $0.99$, innate opinion $s_0=-0.98$ at the center, and $s_\ell=0.16$ at every leaf $\ell$. Then $d_0=5.94$, $d_\ell=0.99$, $\rho(M)=0.653$, and $\rho_{\max}=0.856$, but $\|M\|_2=1.219$. The equilibrium is
\[z^*=(-0.1261,\ 0.0177,\dots,0.0177),\]
and, starting from $z^{(0)}=s$, the first errors are given below.

\begin{center}\footnotesize
\begin{tabular}{@{}cccc@{}}
\hline
$t$ & $\|e^{(t)}\|_2$ & $\|e^{(t)}\|_{D+I}$ & $\|e^{(t)}\|_\infty$\\
\hline
0 & 0.9223 & 2.3027 & 0.8539\\
1 & \textbf{1.0477} & 1.5026 & 0.4248\\
2 & 0.3927 & 0.9805 & 0.3636\\
3 & \textbf{0.4461} & 0.6398 & 0.1809\\
\hline
\end{tabular}
\end{center}

\noindent The Euclidean error increases at $t=1$ and $t=3$, while the weighted and sup-norm errors decrease monotonically, as Theorem~\ref{thm:conv} guarantees. At $t=0$ the error is concentrated at the hub ($e^{(0)}_0=-0.854$). One step later, the hub's error has almost vanished ($e^{(1)}_0=0.122$), but each of the six leaves has inherited about half of it ($e^{(1)}_\ell=-0.425$), and $6\times0.5^2>1$. Reproduction code is in \texttt{paper\_code/star\_counterexample.py} in the code repository.

%% file: sections/app-experiments.tex
\section{Additional Experimental Details and Results}\label{app:exp}

\subsection{Network Generation and Parameters}
Each synthetic network is generated in five steps. (1)~Draw $c$ community sizes uniformly in $[100,200]$ (in E3, the sizes are then scaled down so that $n\le400$, keeping at least $50$ users per community). (2)~Sample an SBM graph, and sample it again until no user is isolated. (3)~For every edge and topic $a$, draw a same-topic weight $w^{[a,a]}\sim U(0.002,1)$, rounded to three decimals. (4)~For every edge and pair of topics $a<b$, draw a cross-topic weight $w^{[a,b]}=w^{[b,a]}\sim U(0.001,\min_e w^{[a,a]}_e\wedge\min_e w^{[b,b]}_e)$, where the minimum is taken over all edges~$e$, also rounded to three decimals. (5)~Draw the innate opinions $s^{[a]}_i\sim\mathcal N(\mu^{[a]}_{s,c(i)},\sigma^2)$, clipped to $[-1,1]$, where $c(i)$ is the community of user $i$ and $\sigma\sim U(0,1)$. Since the smallest same-topic weight is almost always $0.002$, step~(4) gives cross-topic weights of $0.001$ or $0.002$, so $\kappa_\times\approx0.05$--$0.16$ in E2. Table~\ref{tab:params} lists the parameter ranges of each experiment.

\begin{figure}[!h]
\centering
\thfig{0.62\figw}{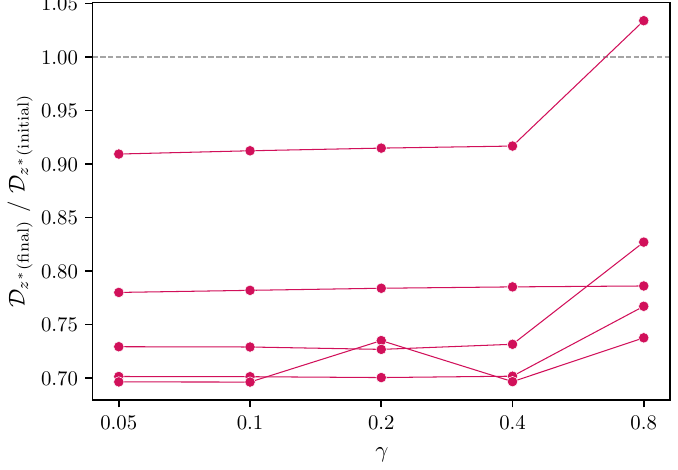}
\caption{Sensitivity of the disagreement reduction to the regularization weight $\gamma$ on five random networks (ratio of final to initial disagreement).}
\label{fig:app-gamma}
\end{figure}

For E2, the innate means are built from a base mean $\bar\mu\sim U(-\ell,\ell)$, plus offsets determined by $(\delta c_1,\delta c_2,\delta t)$ and uniform noise in $[-0.1,0.1]$, where $\ell$ keeps every mean inside $[-1,1]$. The parameters $\delta c_a$ and $\delta t$ are drawn from $[0.1,0.3]$ (low) or $[0.7,0.9]$ (high), so, with the noise, the resulting gaps fall approximately in $[0,0.4]$ and $[0.6,1]$. In case ME3, the topic on which the communities disagree is drawn once per structural case. The recommender uses $\epsilon=0.2$, $\tau=0.01$, $\eta=0.5$, and $\gamma=0.2$. The value of $\gamma$ was chosen after testing $\gamma\in\{0.05,0.1,0.2,0.4,0.8\}$ on five networks. The disagreement reductions did not change much up to $0.4$ and became weaker at $0.8$ (Fig.~\ref{fig:app-gamma}), and $0.2$ is also the value used in~\cite{filter-bubbles}.

\begin{table}[!h]
\caption{Parameter ranges of the synthetic experiments. The controlled-coupling reruns use the same generators as E2 and E3 (random).}
\label{tab:params}
\centering\footnotesize
\begin{tabular}{@{}lccc@{}}
\hline
 & E1 & E2 & E3 (random)\\
\hline
networks & 100 & 1{,}200 & 15\\
communities $c$ & 2--5 & 2 & 2--5, $n\le400$\\
topics $m$ & 2--10 & 2 & 2--5\\
$p_{\mathrm{in}}$ & $[0.09,0.3]$ & from $(\hat\mu,\hat k)$ & $[0.09,0.3]$\\
$p_{\mathrm{out}}$ & $[0.001,0.08]$ & from $(\hat\mu,\hat k)$ & $[0.001,0.08]$\\
community means & $U(-1,1)$ & cases ME1--ME3 & $U(-1,1)$\\
\hline
\end{tabular}
\end{table}

\subsection{Convergence (E1)}

\begin{figure}[!h]
\centering
\thfig{\figw}{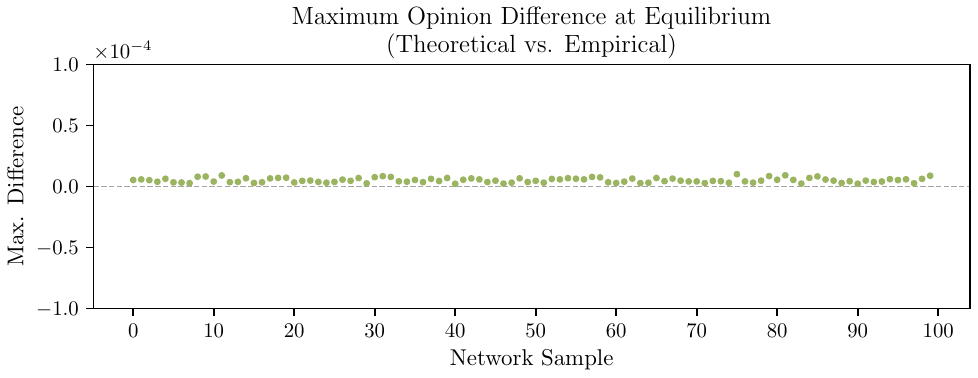}\\[4pt]
\thfig{\figw}{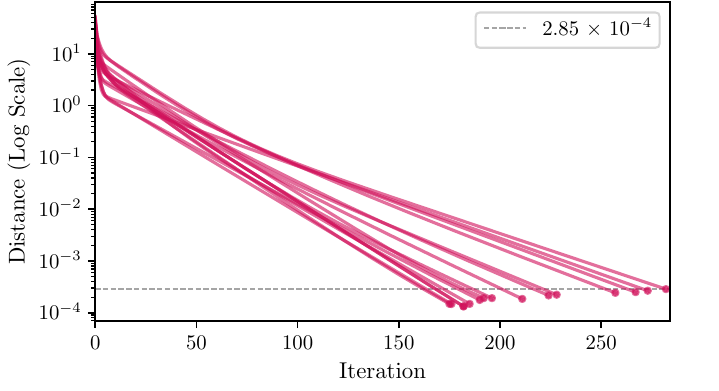}
\caption{Largest entry-wise difference between the simulated and closed-form equilibria in E1, for 100 networks (top), and Euclidean distance to $z^*$ along the process for 15 of them (bottom, log scale).}
\label{fig:app-conv}
\end{figure}

\subsection{Initial Conditions (E2)}

\begin{figure*}[!t]
\centering
\includegraphics[width=\textwidth]{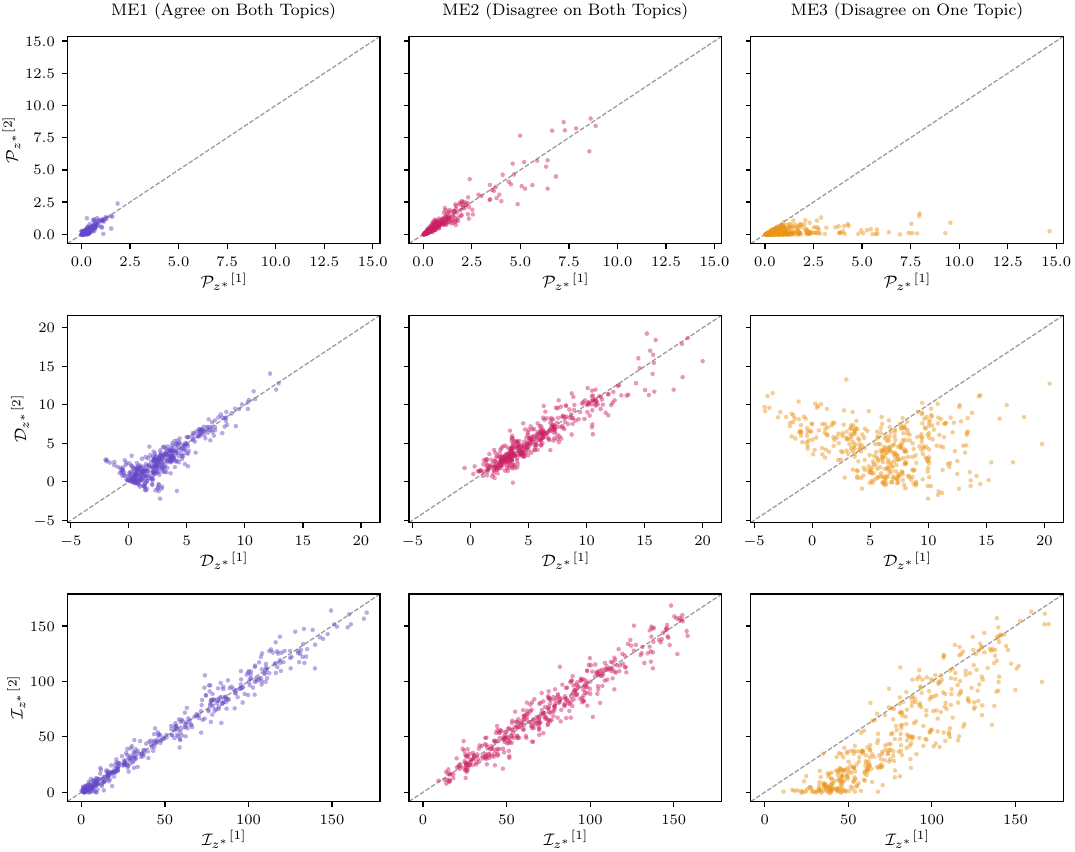}
\caption{Per-topic polarization (top), disagreement (middle), and internal conflict (bottom) in E2 with weak coupling, topic~1 versus topic~2, for all 1{,}200 networks, with one column per opinion case (same axes in each row). In ME1 and ME2 the points lie on the diagonal. In ME3 they leave it, so the conflict concentrates on the contested topic (topic~1 here; the contested topic is drawn once per structural case).}
\label{fig:app-topic}
\end{figure*}

\paragraph*{Seeded rerun}
The E2 figures in the main text and Fig.~\ref{fig:app-topic} come from a seeded rerun of the original generator (\texttt{paper\_code/exp\_coupling.py e2weak}). Its case averages reproduce those reported in~\cite{tellechea-2026} within sampling error (e.g., mean polarization $2.54$ versus $2.3$ for PR1/ME2).

\subsection{Recommendation Algorithm (E3)}

\begin{figure}[!h]
\centering
\thfig{\figw}{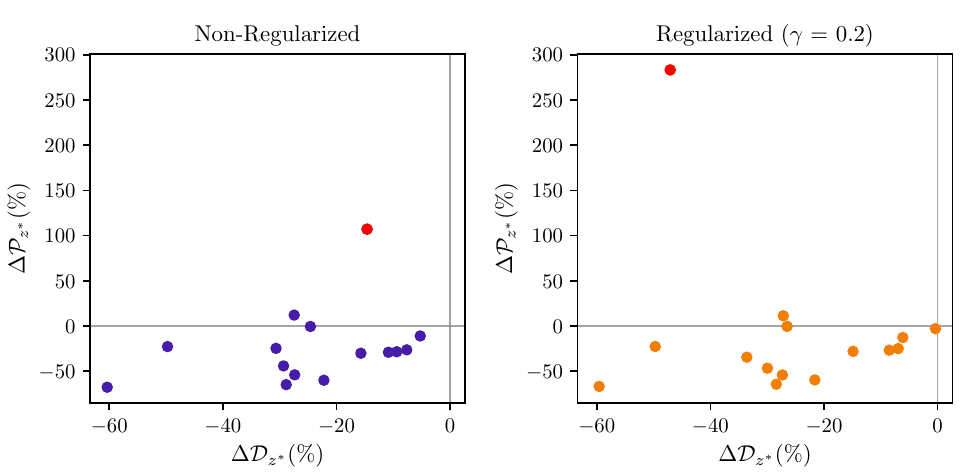}
\caption{Relative change of equilibrium disagreement and polarization after the recommender in E3, on 15 weakly coupled SBM networks (left: NR, right: RR). The red point is network~13.}
\label{fig:rec-random}
\end{figure}

\begin{figure}[!h]
\centering
\thfig{0.9\figw}{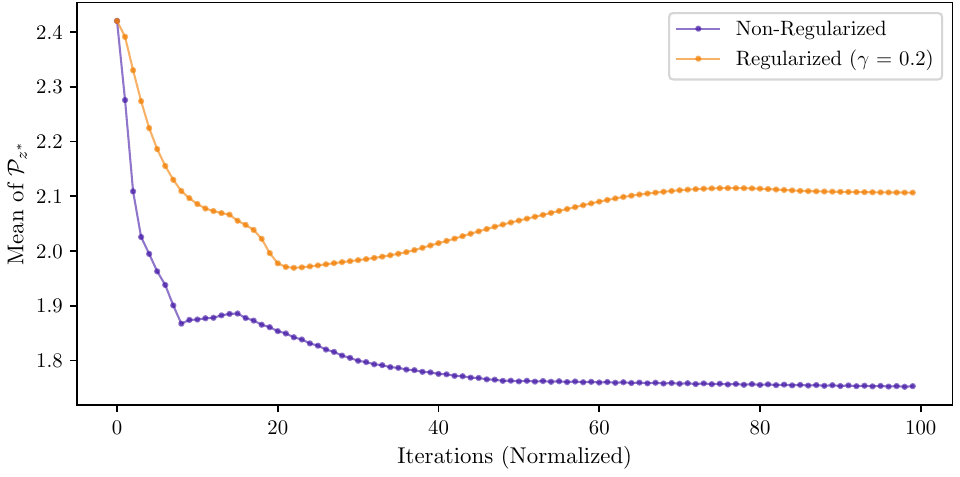}\\[2pt]
\thfig{0.9\figw}{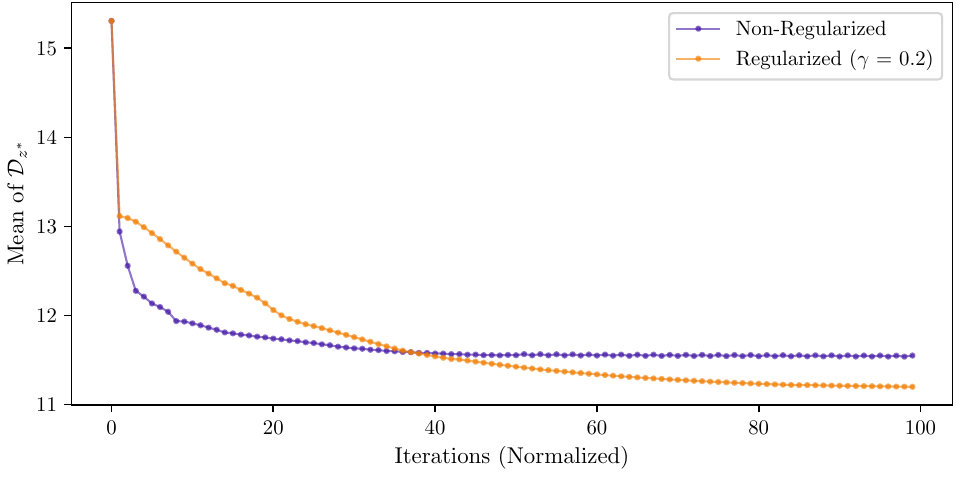}\\[2pt]
\thfig{0.9\figw}{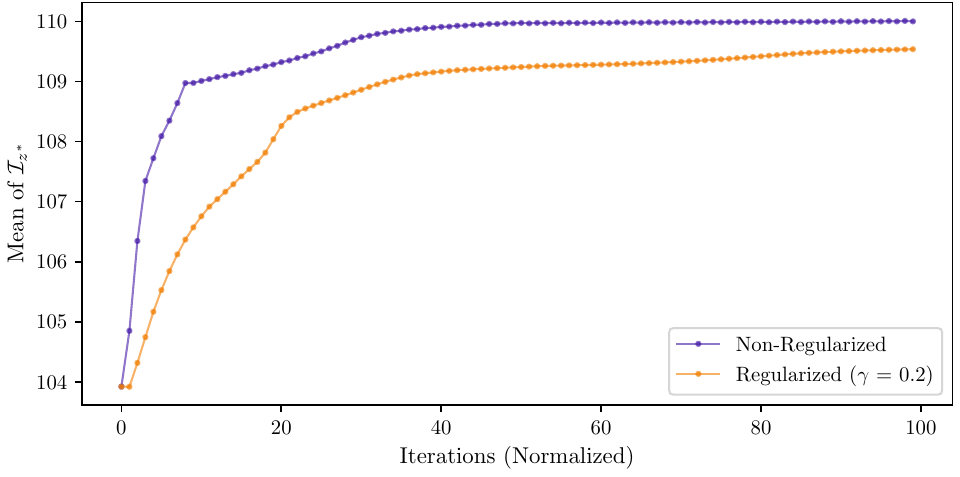}
\caption{Polarization (top), disagreement (middle), and internal conflict (bottom) in E3, averaged over the 15 weakly coupled networks along the (normalized) iterations of the recommender. Internal conflict absorbs the reductions in the other two metrics, in line with Theorem~\ref{thm:var}.}
\label{fig:app-avg}
\end{figure}

\begin{figure}[!h]
\centering
\thfig{\figw}{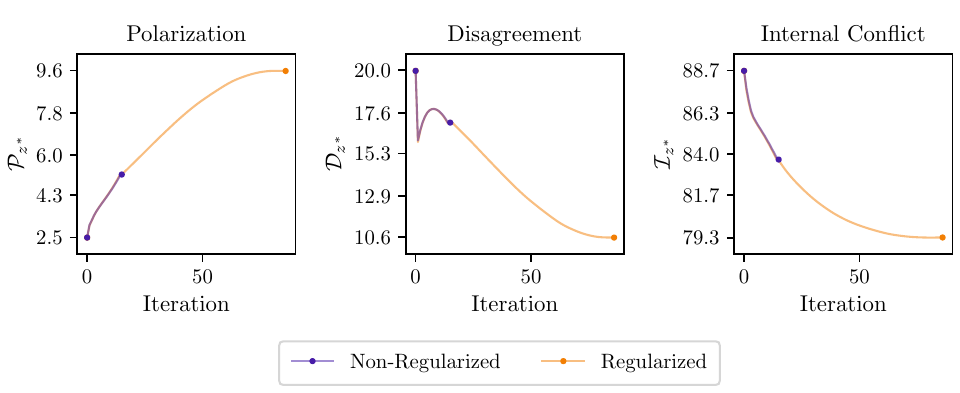}
\caption{Trajectories of the outlier network~13 ($m=5$) in E3. Polarization grows by about $2\times$ (NR) and $4\times$ (RR), while disagreement and internal conflict fall. The per-topic analysis of~\cite{tellechea-2026} attributes the whole polarization increase to topic~1.}
\label{fig:app-nw13}
\end{figure}

\begin{figure}[!h]
\centering
\thfig{\figw}{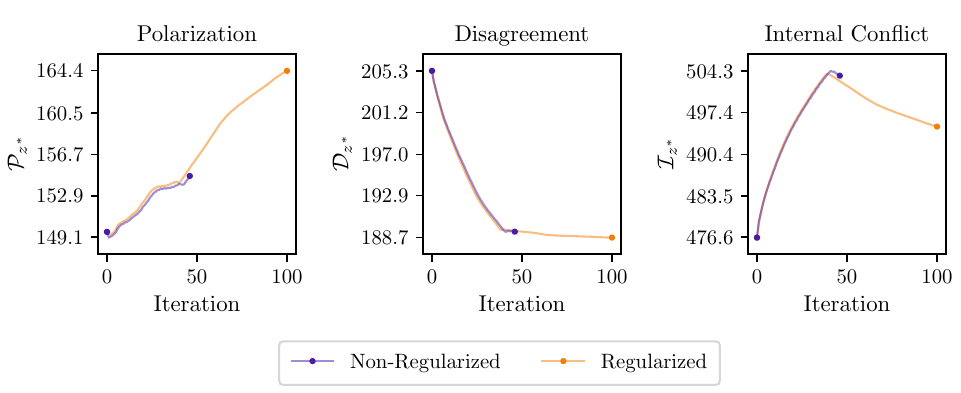}\\[2pt]
\thfig{\figw}{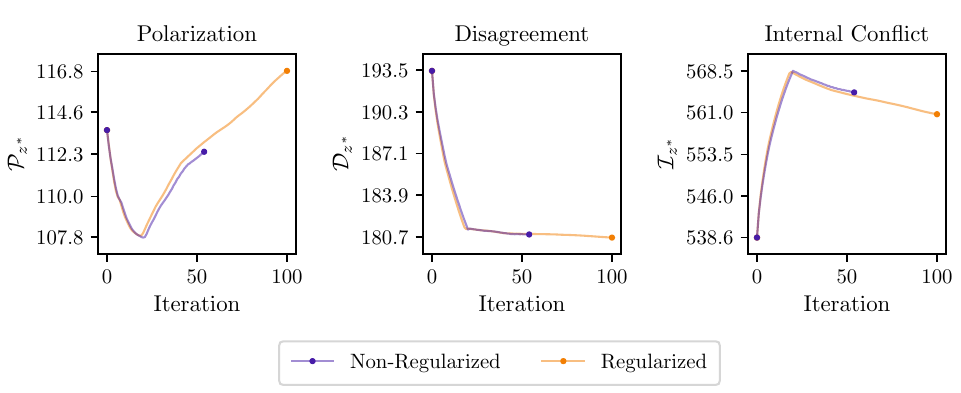}\\[2pt]
\thfig{\figw}{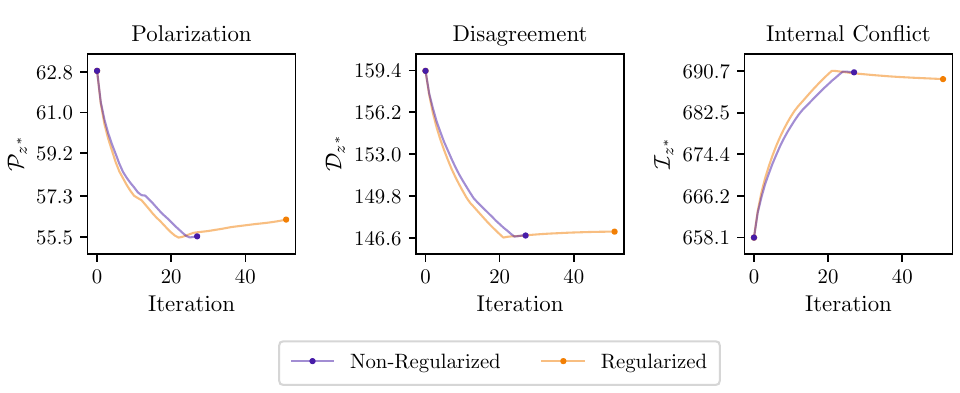}
\caption{Metric trajectories on the Reddit network under the recommender for $\alpha=0$ (top), $0.25$ (middle), and $1$ (bottom), from~\cite{tellechea-2026}.}
\label{fig:app-reddit}
\end{figure}

\paragraph*{Reddit rerun}
Fig.~\ref{fig:rec-reddit} comes from a rerun on the Reddit network (\texttt{paper\_code/exp\_coupling.py reddit}). Since the network and the optimizer are deterministic, the original optimizer reproduces the polarization changes of~\cite{tellechea-2026} within $0.1$ percentage points at $\alpha\in\{0,0.25,0.75,1\}$. At $\alpha=0.5$, the rerun gives a larger decrease ($-9.4\%$ for NR and $-8.3\%$ for RR, against $-5.8\%$ and $-7.0\%$), which does not change the conclusions. With the monotone optimizer, polarization changes by $+2.9\%$, $-5.1\%$, $-9.3\%$, $-9.8\%$, and $-11.6\%$ (NR) for $\alpha=0,0.25,0.5,0.75,1$, and NR reduces disagreement by $6$--$8\%$ in all cases. The innate opinions differ between the two topics (economic: $37.7\%$ Left, $30.7\%$ Right; social: $46.7\%$ Lib, $24.3\%$ Auth), which shifts the per-topic trajectories relative to each other.

\subsection{Controlled-Coupling Reruns of E2 and E3}
\paragraph*{Construction}
Each network is generated exactly as in the original experiment. Its same-topic blocks are kept, and every cross-topic block is replaced by $A^{[a,b]}=\alpha(A^{[a,a]}+A^{[b,b]})/2$ on the same edges. This keeps Assumption~\ref{asp:sym}, adds no new edges, and does not change the innate opinions, so the differences across $\alpha$ are only due to coupling. Note that coupling also raises every degree, by about a factor $1+\alpha$ when $m=2$. The code is in \texttt{paper\_code/exp\_coupling.py} and \texttt{paper\_code/res\_coupling.py} in the code repository.

\paragraph*{E2 summary}
Table~\ref{tab:e2c} lists the medians over the 1{,}200 networks.

\begin{table}[!h]
\caption{Medians in the controlled-coupling version of E2, over all 1{,}200 networks or over the cases indicated in each row.}
\label{tab:e2c}
\centering\footnotesize
\begin{tabular}{@{}lccccc@{}}
\hline
$\alpha$ & 0 & 0.1 & 0.25 & 0.5 & 1\\
\hline
ME3 asymmetry, PR1 & 0.79 & 0.66 & 0.51 & 0.40 & 0.32\\
ME3 asymmetry, PR2 & 0.84 & 0.65 & 0.50 & 0.39 & 0.29\\
ME3 $|\mu^{[1]}-\mu^{[2]}|$ & 0.341 & 0.057 & 0.025 & 0.013 & 0.007\\
$(\Mz[s]-\Mz[z^*])/\Pz[s]$ & 0 & 0.007 & 0.007 & 0.007 & 0.007\\
share with some $\Dz^{[a]}<0$ & 0 & 0.47 & 0.53 & 0.57 & 0.62\\
\hline
\end{tabular}
\end{table}

\begin{figure*}[!t]
\centering
\includegraphics[width=0.75\textwidth]{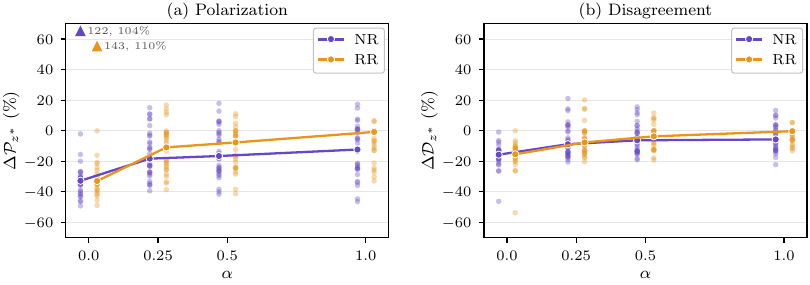}
\caption{Controlled-coupling version of E3 using the \emph{original} optimizer of~\cite{tellechea-2026} (same 30 networks as Fig.~\ref{fig:e3c}). Disagreement increases in a substantial share of coupled runs, an optimizer artifact corrected by the monotone variant.}
\label{fig:app-e3thesis}
\end{figure*}

\paragraph*{Optimizer for E3}
Unlike~\cite{filter-bubbles}, we do not keep the degrees exactly fixed. In our tests, the alternating minimization of~\cite{filter-bubbles} tended to undo each step when projecting back onto the constraints, due to the number of coupled blocks. Therefore, we use projected gradient descent with a small tolerance $\tau$ on the degrees.
The original optimizer takes the full step $\eta\|A\|_F/\|\nabla_A f\|_F$, where $f$ is $f_{\mathrm{NR}}$ or $f_{\mathrm{RR}}$, projects it heuristically (mask, symmetrization, clipping, degree rescaling, and Frobenius ball), and stops when $|\Delta\Dz|<10^{-3}$. However, nothing guarantees that the projected step decreases the objective. On weakly coupled networks this was rarely visible, but with coupling it \emph{increased} disagreement in $27$--$33\%$ of the NR runs and $13$--$17\%$ of the RR runs, by up to $21\%$, and most NR runs stopped within about 10 iterations (Fig.~\ref{fig:app-e3thesis}). The \emph{monotone} variant used in Section~\ref{sec:res-rec} halves the step, up to 12 times, until the objective $f$ strictly decreases. It stops when no step decreases $f$, or when the relative decrease falls below $10^{-4}$. With this variant, NR does not increase disagreement in any of the 120 runs (in 13 coupled runs no step is accepted, so the network does not change). For RR, disagreement may rise while $f_{\mathrm{RR}}$ falls (in $23$--$27\%$ of the coupled runs), because the regularizer is part of the objective. The qualitative conclusions are the same under both optimizers. At $\alpha=0$, the largest polarization increase is $+122\%$ (NR, original) or $+156\%$ (NR, monotone), and for $\alpha\ge0.25$ it is at most $17.9\%$ and $2.5\%$, respectively.

\subsection{Reproducibility Note}
While preparing this article, we found that the routine computing the same-topic and cross-topic terms of per-topic disagreement in the original code reset its cross-topic sum inside the topic loop. As a result, it dropped the cross-topic terms of the last topic(s). This error does not affect any global metric, per-topic polarization, per-topic disagreement $\Dz^{[a]}$, or any result reported in the main text. It only affected the figures of~\cite{tellechea-2026} that separate these two terms, which we therefore do not use. A corrected version of the code accompanies this article.

All synthetic reruns use the random seed $20261028$. However, in the code used for them, one parameter of the network generator (the standard deviation $\sigma$ of the innate opinions) was drawn from a separate generator that was not seeded. Therefore, rerunning the synthetic experiments reproduces our results up to sampling variation, but not exactly. The current version of the code seeds both generators, so future reruns are exactly reproducible. The Reddit experiment is deterministic and is not affected.

%% file: arxiv.bbl
\begin{thebibliography}{38}
\providecommand{\natexlab}[1]{#1}
\providecommand{\url}[1]{#1}
\csname url@samestyle\endcsname
\providecommand{\newblock}{\relax}
\providecommand{\bibinfo}[2]{#2}
\providecommand{\BIBentrySTDinterwordspacing}{\spaceskip=0pt\relax}
\providecommand{\BIBentryALTinterwordstretchfactor}{4}
\providecommand{\BIBentryALTinterwordspacing}{\spaceskip=\fontdimen2\font plus
\BIBentryALTinterwordstretchfactor\fontdimen3\font minus
  \fontdimen4\font\relax}
\providecommand{\BIBforeignlanguage}[2]{{%
\expandafter\ifx\csname l@#1\endcsname\relax
\typeout{** WARNING: IEEEtranN.bst: No hyphenation pattern has been}%
\typeout{** loaded for the language `#1'. Using the pattern for}%
\typeout{** the default language instead.}%
\else
\language=\csname l@#1\endcsname
\fi
#2}}
\providecommand{\BIBdecl}{\relax}
\BIBdecl

\bibitem[Ausat(2023)]{ausat-2023}
\BIBentryALTinterwordspacing
A.~M.~A. Ausat, ``The {Role} of {Social} {Media} in {Shaping} {Public}
  {Opinion} and {Its} {Influence} on {Economic} {Decisions},'' \emph{Technology
  and Society Perspectives (TACIT)}, vol.~1, no.~1, pp. 35--44, Aug. 2023.
  [Online]. Available:
  \url{https://journal.literasisainsnusantara.com/index.php/tacit/article/view/37}
\BIBentrySTDinterwordspacing

\bibitem[Weeks et~al.(2017)Weeks, Ardèvol-Abreu, and Gil~de
  Zúñiga]{weeks-2017}
\BIBentryALTinterwordspacing
B.~E. Weeks, A.~Ardèvol-Abreu, and H.~Gil~de Zúñiga, ``Online {Influence}?
  {Social} {Media} {Use}, {Opinion} {Leadership}, and {Political}
  {Persuasion},'' \emph{International Journal of Public Opinion Research},
  vol.~29, no.~2, pp. 214--239, Jun. 2017. [Online]. Available:
  \url{https://doi.org/10.1093/ijpor/edv050}
\BIBentrySTDinterwordspacing

\bibitem[Bozdag(2013)]{bozdag-2013}
\BIBentryALTinterwordspacing
E.~Bozdag, ``Bias in algorithmic filtering and personalization,'' \emph{Ethics
  and Information Technology}, vol.~15, no.~3, pp. 209--227, Sep. 2013.
  [Online]. Available: \url{https://doi.org/10.1007/s10676-013-9321-6}
\BIBentrySTDinterwordspacing

\bibitem[Zhang and Liu(2021)]{zhang-2021}
\BIBentryALTinterwordspacing
M.~Zhang and Y.~Liu, ``A commentary of {TikTok} recommendation algorithms in
  {MIT} {Technology} {Review} 2021,'' \emph{Fundamental Research}, vol.~1,
  no.~6, pp. 846--847, Nov. 2021. [Online]. Available:
  \url{https://www.sciencedirect.com/science/article/pii/S2667325821002235}
\BIBentrySTDinterwordspacing

\bibitem[Pariser(2011)]{pariser}
E.~Pariser, \emph{The {Filter} {Bubble}: {What} the {Internet} {Is} {Hiding}
  from {You}}.\hskip 1em plus 0.5em minus 0.4em\relax The Penguin Group, 2011.

\bibitem[Levin et~al.(2021)Levin, Milner, and Perrings]{levin-2021}
\BIBentryALTinterwordspacing
S.~A. Levin, H.~V. Milner, and C.~Perrings, ``The {Dynamics} of {Political}
  {Polarization},'' \emph{Proceedings of the National Academy of Sciences of
  the United States of America}, vol. 118, no.~50, p. e2116950118, Dec. 2021.
  [Online]. Available:
  \url{https://www.pnas.org/doi/abs/10.1073/pnas.2116950118}
\BIBentrySTDinterwordspacing

\bibitem[Musco et~al.(2018)Musco, Musco, and Tsourakakis]{fj-3}
\BIBentryALTinterwordspacing
C.~Musco, C.~Musco, and C.~E. Tsourakakis, ``Minimizing {Polarization} and
  {Disagreement} in {Social} {Networks},'' in \emph{Proceedings of the 2018
  {World} {Wide} {Web} {Conference}}, ser. {WWW} '18.\hskip 1em plus 0.5em
  minus 0.4em\relax Republic and Canton of Geneva, CHE: International World
  Wide Web Conferences Steering Committee, Apr. 2018, pp. 369--378. [Online].
  Available: \url{https://doi.org/10.1145/3178876.3186103}
\BIBentrySTDinterwordspacing

\bibitem[Matakos et~al.(2017)Matakos, Terzi, and Tsaparas]{fj-2}
\BIBentryALTinterwordspacing
A.~Matakos, E.~Terzi, and P.~Tsaparas, ``Measuring and {Moderating} {Opinion}
  {Polarization} in {Social} {Networks},'' \emph{Data Mining and Knowledge
  Discovery}, vol.~31, no.~5, pp. 1480--1505, Jul. 2017. [Online]. Available:
  \url{https://doi.org/10.1007/s10618-017-0527-9}
\BIBentrySTDinterwordspacing

\bibitem[Chitra and Musco(2020)]{filter-bubbles}
\BIBentryALTinterwordspacing
U.~Chitra and C.~Musco, ``Analyzing the {Impact} of {Filter} {Bubbles} on
  {Social} {Network} {Polarization},'' in \emph{Proceedings of the 13th
  {International} {Conference} on {Web} {Search} and {Data} {Mining}}, ser.
  {WSDM} '20.\hskip 1em plus 0.5em minus 0.4em\relax New York, NY, USA:
  Association for Computing Machinery, Jan. 2020, pp. 115--123. [Online].
  Available: \url{https://dl.acm.org/doi/10.1145/3336191.3371825}
\BIBentrySTDinterwordspacing

\bibitem[Friedkin and Johnsen(1990)]{fj-model}
\BIBentryALTinterwordspacing
N.~E. Friedkin and E.~C. Johnsen, ``Social {Influence} and {Opinions},''
  \emph{The Journal of Mathematical Sociology}, vol.~15, no. 3-4, pp. 193--206,
  1990, publisher: Routledge. [Online]. Available:
  \url{https://doi.org/10.1080/0022250X.1990.9990069}
\BIBentrySTDinterwordspacing

\bibitem[Bindel et~al.(2015)Bindel, Kleinberg, and Oren]{bindel-2015}
D.~Bindel, J.~Kleinberg, and S.~Oren, ``How bad is forming your own opinion?''
  \emph{Games and Economic Behavior}, vol.~92, pp. 248--265, 2015.

\bibitem[Converse(1964)]{converse-1964}
P.~E. Converse, ``The nature of belief systems in mass publics,'' in
  \emph{Ideology and Discontent}, D.~E. Apter, Ed.\hskip 1em plus 0.5em minus
  0.4em\relax New York: Free Press, 1964, pp. 206--261.

\bibitem[Baldassarri and Gelman(2008)]{baldassarri-2008}
D.~Baldassarri and A.~Gelman, ``Partisans without constraint: Political
  polarization and trends in {American} public opinion,'' \emph{American
  Journal of Sociology}, vol. 114, no.~2, pp. 408--446, 2008.

\bibitem[DellaPosta(2020)]{dellaposta-2020}
D.~DellaPosta, ``Pluralistic collapse: The ``oil spill'' model of mass opinion
  polarization,'' \emph{American Sociological Review}, vol.~85, no.~3, pp.
  507--536, 2020.

\bibitem[Parsegov et~al.(2017)Parsegov, Proskurnikov, Tempo, and
  Friedkin]{parsegov-2015}
S.~E. Parsegov, A.~V. Proskurnikov, R.~Tempo, and N.~E. Friedkin, ``Novel
  multidimensional models of opinion dynamics in social networks,'' \emph{IEEE
  Transactions on Automatic Control}, vol.~62, no.~5, pp. 2270--2285, May 2017.

\bibitem[Friedkin et~al.(2016)Friedkin, Proskurnikov, Tempo, and
  Parsegov]{friedkin-2016}
N.~E. Friedkin, A.~V. Proskurnikov, R.~Tempo, and S.~E. Parsegov, ``Network
  science on belief system dynamics under logic constraints,'' \emph{Science},
  vol. 354, no. 6310, pp. 321--326, 2016.

\bibitem[Zhou and Wu(2022)]{zhou-2022}
\BIBentryALTinterwordspacing
Q.~Zhou and Z.~Wu, ``Multidimensional {Friedkin}-{Johnsen} model with
  increasing stubbornness in social networks,'' \emph{Information Sciences},
  vol. 600, pp. 170--188, Jul. 2022. [Online]. Available:
  \url{https://linkinghub.elsevier.com/retrieve/pii/S0020025522003164}
\BIBentrySTDinterwordspacing

\bibitem[Baumann et~al.(2021)Baumann, Lorenz-Spreen, Sokolov, and
  Starnini]{baumann-2021}
F.~Baumann, P.~Lorenz-Spreen, I.~M. Sokolov, and M.~Starnini, ``Emergence of
  polarized ideological opinions in multidimensional topic spaces,''
  \emph{Physical Review X}, vol.~11, no.~1, p. 011012, 2021.

\bibitem[Colacrai et~al.(2024)Colacrai, Cinus, De~Francisci~Morales, and
  Starnini]{dataset}
\BIBentryALTinterwordspacing
E.~Colacrai, F.~Cinus, G.~De~Francisci~Morales, and M.~Starnini, ``Navigating
  multidimensional ideologies with {Reddit}'s political compass: Economic
  conflict and social affinity,'' in \emph{Proceedings of the ACM on Web
  Conference 2024}, ser. WWW '24.\hskip 1em plus 0.5em minus 0.4em\relax New
  York, NY, USA: Association for Computing Machinery, 2024, p. 2582–2593.
  [Online]. Available: \url{https://doi.org/10.1145/3589334.3645606}
\BIBentrySTDinterwordspacing

\bibitem[DeGroot(1974)]{degroot-model}
\BIBentryALTinterwordspacing
M.~H. DeGroot, ``Reaching a {Consensus},'' \emph{Journal of the American
  Statistical Association}, vol.~69, no. 345, pp. 118--121, Mar. 1974.
  [Online]. Available:
  \url{http://www.tandfonline.com/doi/abs/10.1080/01621459.1974.10480137}
\BIBentrySTDinterwordspacing

\bibitem[Proskurnikov and Tempo(2017)]{proskurnikov-2017}
A.~V. Proskurnikov and R.~Tempo, ``A tutorial on modeling and analysis of
  dynamic social networks. {Part I},'' \emph{Annual Reviews in Control},
  vol.~43, pp. 65--79, 2017.

\bibitem[Chen et~al.(2018)Chen, Lijffijt, and De~Bie]{fj-1}
\BIBentryALTinterwordspacing
X.~Chen, J.~Lijffijt, and T.~De~Bie, ``Quantifying and {Minimizing} {Risk} of
  {Conflict} in {Social} {Networks},'' in \emph{Proceedings of the 24th {ACM}
  {SIGKDD} {International} {Conference} on {Knowledge} {Discovery} \& {Data}
  {Mining}}, ser. {KDD} '18.\hskip 1em plus 0.5em minus 0.4em\relax New York,
  NY, USA: Association for Computing Machinery, Jul. 2018, pp. 1197--1205.
  [Online]. Available: \url{https://dl.acm.org/doi/10.1145/3219819.3220074}
\BIBentrySTDinterwordspacing

\bibitem[Abebe et~al.(2018)Abebe, Kleinberg, Parkes, and Tsourakakis]{fj-4}
\BIBentryALTinterwordspacing
R.~Abebe, J.~Kleinberg, D.~Parkes, and C.~E. Tsourakakis, ``Opinion {Dynamics}
  with {Varying} {Susceptibility} to {Persuasion},'' in \emph{Proceedings of
  the 24th {ACM} {SIGKDD} {International} {Conference} on {Knowledge}
  {Discovery} \& {Data} {Mining}}, ser. {KDD} '18.\hskip 1em plus 0.5em minus
  0.4em\relax New York, NY, USA: Association for Computing Machinery, Jul.
  2018, pp. 1089--1098. [Online]. Available:
  \url{https://dl.acm.org/doi/10.1145/3219819.3219983}
\BIBentrySTDinterwordspacing

\bibitem[Gionis et~al.(2013)Gionis, Terzi, and Tsaparas]{fj-5}
\BIBentryALTinterwordspacing
A.~Gionis, E.~Terzi, and P.~Tsaparas, ``Opinion {Maximization} in {Social}
  {Networks},'' in \emph{Proceedings of the 2013 SIAM International Conference
  on Data Mining (SDM)}, May 2013, pp. 387--395. [Online]. Available:
  \url{https://epubs.siam.org/doi/abs/10.1137/1.9781611972832.43}
\BIBentrySTDinterwordspacing

\bibitem[Li and Zhao(2021)]{li-eval}
Y.~Li and H.~Zhao, ``Evaluation and {Control} of {Opinion} {Polarization} and
  {Disagreement}: {A} {Review},'' \emph{International Journal of Crowd
  Science}, vol.~5, no.~2, pp. 114--128, Aug. 2021.

\bibitem[Etesami et~al.(2013)Etesami, Başar, Nedić, and Touri]{etesami-2013}
\BIBentryALTinterwordspacing
S.~R. Etesami, T.~Başar, A.~Nedić, and B.~Touri, ``Termination time of
  multidimensional {Hegselmann}-{Krause} opinion dynamics,'' in \emph{2013
  {American} {Control} {Conference}}.\hskip 1em plus 0.5em minus 0.4em\relax
  Washington, DC, USA: IEEE, Jun. 2013, pp. 1255--1260. [Online]. Available:
  \url{https://ieeexplore.ieee.org/abstract/document/6580008}
\BIBentrySTDinterwordspacing

\bibitem[Stamoulas and Rathinam(2018)]{stamoulas-2018}
\BIBentryALTinterwordspacing
S.~T. Stamoulas and M.~Rathinam, ``Convergence, {Stability}, and {Robustness}
  of {Multidimensional} {Opinion} {Dynamics} in {Continuous} {Time},''
  \emph{SIAM Journal on Control and Optimization}, vol.~56, no.~3, pp.
  1938--1967, Jan. 2018, publisher: Society for Industrial and Applied
  Mathematics. [Online]. Available:
  \url{https://epubs.siam.org/doi/abs/10.1137/15M1031643}
\BIBentrySTDinterwordspacing

\bibitem[Lorenz(2003)]{lorenz-2003}
J.~Lorenz, ``Multidimensional opinion dynamics when confidence changes,''
  \url{https://api.semanticscholar.org/CorpusID:214686166}, Apr. 2003,
  [Accessed 2025-January-07].

\bibitem[Pedraza et~al.(2021)Pedraza, Pinasco, Saintier, and
  Balenzuela]{pedraza-2021}
\BIBentryALTinterwordspacing
L.~Pedraza, J.~P. Pinasco, N.~Saintier, and P.~Balenzuela, ``An analytical
  formulation for multidimensional continuous opinion models,'' \emph{Chaos,
  Solitons \& Fractals}, vol. 152, p. 111368, Nov. 2021. [Online]. Available:
  \url{https://www.sciencedirect.com/science/article/pii/S0960077921007220}
\BIBentrySTDinterwordspacing

\bibitem[Nguyen et~al.(2014)Nguyen, Hui, Harper, Terveen, and
  Konstan]{nguyen-2014}
\BIBentryALTinterwordspacing
T.~T. Nguyen, P.-M. Hui, F.~M. Harper, L.~Terveen, and J.~A. Konstan,
  ``Exploring the filter bubble: the effect of using recommender systems on
  content diversity,'' in \emph{Proceedings of the 23rd International
  Conference on World Wide Web}, ser. WWW '14.\hskip 1em plus 0.5em minus
  0.4em\relax New York, NY, USA: Association for Computing Machinery, 2014, p.
  677–686. [Online]. Available: \url{https://doi.org/10.1145/2566486.2568012}
\BIBentrySTDinterwordspacing

\bibitem[Areeb et~al.(2023)Areeb, Nadeem, Sohail, Imam, Doctor, Himeur,
  Hussain, and Amira]{areeb-2023}
\BIBentryALTinterwordspacing
Q.~M. Areeb, M.~Nadeem, S.~S. Sohail, R.~Imam, F.~Doctor, Y.~Himeur,
  A.~Hussain, and A.~Amira, ``Filter bubbles in recommender systems: Fact or
  fallacy—a systematic review,'' \emph{WIREs Data Mining and Knowledge
  Discovery}, vol.~13, no.~6, p. e1512, 2023. [Online]. Available:
  \url{https://wires.onlinelibrary.wiley.com/doi/abs/10.1002/widm.1512}
\BIBentrySTDinterwordspacing

\bibitem[DiFranzo and Gloria-Garcia(2017)]{difranzo-2017}
\BIBentryALTinterwordspacing
D.~DiFranzo and K.~Gloria-Garcia, ``Filter bubbles and fake news,''
  \emph{XRDS}, vol.~23, no.~3, pp. 32--35, Apr. 2017. [Online]. Available:
  \url{https://dl.acm.org/doi/10.1145/3055153}
\BIBentrySTDinterwordspacing

\bibitem[Tellechea~Coluccio(2026)]{tellechea-2026}
I.~J. Tellechea~Coluccio, ``The impact of multidimensional opinions and
  recommendation algorithms on social network polarization,'' M.Sc. thesis,
  Departamento de Ciencias de la Computaci{\'o}n, Universidad de Chile, 2026.

\bibitem[Dunbar(1992)]{dunbar-1992}
\BIBentryALTinterwordspacing
R.~I.~M. Dunbar, ``Neocortex size as a constraint on group size in primates,''
  \emph{Journal of Human Evolution}, vol.~22, no.~6, p. 469–493, Jun. 1992.
  [Online]. Available:
  \url{https://www.sciencedirect.com/science/article/pii/004724849290081J}
\BIBentrySTDinterwordspacing

\bibitem[Dunbar(2020)]{dunbar-2020}
\BIBentryALTinterwordspacing
------, ``Structure and function in human and primate social networks:
  implications for diffusion, network stability and health,'' \emph{Proceedings
  of the Royal Society A: Mathematical, Physical and Engineering Sciences},
  vol. 476, no. 2240, p. 20200446, Aug. 2020. [Online]. Available:
  \url{https://royalsocietypublishing.org/doi/10.1098/rspa.2020.0446}
\BIBentrySTDinterwordspacing

\bibitem[Lancichinetti et~al.(2008)Lancichinetti, Fortunato, and
  Radicchi]{lancichinetti-2008}
\BIBentryALTinterwordspacing
A.~Lancichinetti, S.~Fortunato, and F.~Radicchi, ``Benchmark graphs for testing
  community detection algorithms,'' \emph{Physical Review E}, vol.~78, no.~4,
  p. 046110, Oct. 2008. [Online]. Available:
  \url{https://link.aps.org/doi/10.1103/PhysRevE.78.046110}
\BIBentrySTDinterwordspacing

\bibitem[Lancichinetti and Fortunato(2009)]{lfr-2009}
\BIBentryALTinterwordspacing
A.~Lancichinetti and S.~Fortunato, ``Community detection algorithms: a
  comparative analysis,'' \emph{Physical Review E}, vol.~80, no.~5, p. 056117,
  Nov. 2009. [Online]. Available: \url{http://arxiv.org/abs/0908.1062}
\BIBentrySTDinterwordspacing

\bibitem[Leskovec and McAuley(2012)]{leskovec-2012}
\BIBentryALTinterwordspacing
J.~Leskovec and J.~McAuley, ``Learning to discover social circles in ego
  networks,'' in \emph{Advances in Neural Information Processing Systems},
  vol.~25.\hskip 1em plus 0.5em minus 0.4em\relax Curran Associates, Inc.,
  2012. [Online]. Available:
  \url{https://proceedings.neurips.cc/paper_files/paper/2012/hash/7a614fd06c325499f1680b9896beedeb-Abstract.html}
\BIBentrySTDinterwordspacing

\end{thebibliography}


\begin{thebibliography}{1}
\providecommand{\url}[1]{#1}
\csname url@samestyle\endcsname
\providecommand{\newblock}{\relax}
\providecommand{\bibinfo}[2]{#2}
\providecommand{\BIBentrySTDinterwordspacing}{\spaceskip=0pt\relax}
\providecommand{\BIBentryALTinterwordstretchfactor}{4}
\providecommand{\BIBentryALTinterwordspacing}{\spaceskip=\fontdimen2\font plus
\BIBentryALTinterwordstretchfactor\fontdimen3\font minus
  \fontdimen4\font\relax}
\providecommand{\BIBforeignlanguage}[2]{{%
\expandafter\ifx\csname l@#1\endcsname\relax
\typeout{** WARNING: IEEEtran.bst: No hyphenation pattern has been}%
\typeout{** loaded for the language `#1'. Using the pattern for}%
\typeout{** the default language instead.}%
\else
\language=\csname l@#1\endcsname
\fi
#2}}
\providecommand{\BIBdecl}{\relax}
\BIBdecl

\bibitem{filter-bubbles}
\BIBentryALTinterwordspacing
U.~Chitra and C.~Musco, ``Analyzing the {Impact} of {Filter} {Bubbles} on
  {Social} {Network} {Polarization},'' in \emph{Proceedings of the 13th
  {International} {Conference} on {Web} {Search} and {Data} {Mining}}, ser.
  {WSDM} '20.\hskip 1em plus 0.5em minus 0.4em\relax New York, NY, USA:
  Association for Computing Machinery, Jan. 2020, pp. 115--123. [Online].
  Available: \url{https://dl.acm.org/doi/10.1145/3336191.3371825}
\BIBentrySTDinterwordspacing

\bibitem{tellechea-2026}
I.~J. Tellechea~Coluccio, ``The impact of multidimensional opinions and
  recommendation algorithms on social network polarization,'' M.Sc. thesis,
  Departamento de Ciencias de la Computaci{\'o}n, Universidad de Chile, 2026.

\end{thebibliography}
